\documentclass[a4paper,runningheads,cleveref, autoref,USenglish,thm-restate]{article}

\usepackage[OT2,T1]{fontenc}
\usepackage[USenglish]{babel}

\usepackage{placeins}

  \usepackage{amsfonts,amsmath,amsthm,amssymb}

\usepackage{mathtools}
\usepackage[utf8]{inputenc}

\providecommand{\keywords}[1]{\textbf{\textit{Keywords---}} #1}

\usepackage{graphicx} 

\newcommand{\LV}[1]{#1}
\newcommand{\SV}[1]{}

\LV{\usepackage[appendix=inline]{apxproof}}
\SV{\usepackage{apxproof}}%
\SV{}

\newtheoremrep{theorem}{Theorem}
\newtheoremrep{proposition}[theorem]{Proposition}
\newtheoremrep{lemma}[theorem]{Lemma}
\newtheoremrep{claim}[theorem]{Claim}
\newtheoremrep{conjecture}[theorem]{Conjecture}
\newtheoremrep{corollary}[theorem]{Corollary}
\theoremstyle{definition}
\newtheoremrep{definition}[theorem]{Definition}
\theoremstyle{remark}
\newtheoremrep{example}[theorem]{Example}
\newtheoremrep{remark}[theorem]{Remark}

\usepackage{todonotes}

\newcommand{\startsymbol}{S'}
\newcommand{\startaux}{S}

\def \emptyword{\lambda}
\def \Ra{\Rightarrow}
\def \es{\emptyset}
\def \l{\lambda}

\title{Descriptional Complexity Aspects of Computationally Complete Matrix Forbidding Grammars}

\author{Henning Fernau \\ \small Fachbereich 4 -- Abteilung Informatikwissenschaften, Universit\"at Trier, \\ \small D-54286 Trier, Germany \\ \small \texttt{fernau@uni-trier.de} \and Lakshmanan Kuppusamy \thanks{Corresponding Author} \\ \small School of Computer Science and Engineering, Vellore Institute of Technology, \\ \small Chennai - 600 127, India \\ \small \texttt{klakshma@vit.ac.in}  \and Indhumathi Raman \\ \small Department of Computing Technologies, SRM Institute of Science and Technology,\\ \small 
Kattankulathur, Chennai - 603 203, India. \\ \small \texttt{indhumar2@srmist.edu.in}  \and György Vaszil \\ \small Faculty of Informatics, Department of Computer Science, University of Debrecen, Hungary. \\ \small \texttt{vaszil.gyorgy@inf.unideb.hu}}

\date{}
\begin{document}
\maketitle 
  
\begin{abstract}
Matrix grammars are one of the first approaches ever proposed in regulated rewriting, prescribing that rules have to be applied in a certain order. 
Semi-conditional grammars introduced the notion of permitting and forbidding contexts in context-free rules.
In this paper, we introduce a new form of matrix grammars, called matrix forbidding grammars, where matrices of context-free rules are considered and each context-free rule is associated with a context so that a rule (in a matrix) can be applied only if this context is not a subword of the current sentential form. Our new formalism is inspired by and related to semiconditional grammars, generalized forbidding grammars and generalized forbidding matrix grammars as previously introduced in the literature. For matrix forbidding grammars, we study a range of descriptional complexity parameters, such as degree (length of forbidden contexts), number of nonterminals,  number of conditional rules, number of matrices containing  conditional rules, and matrix length, in order to explore the Pareto frontier (set of solutions that represents the best trade-off between all the parameters) of computational completeness. 

\vspace{0.5cm}
\noindent\keywords{Matrix grammars; (Generalized) Forbidding Grammars; Generalized Forbidding Matrix; Computational Completeness; Descriptional Complexity}
\end{abstract}

\setcounter{footnote}{0}

\section{Introduction}

Matrix grammars are presumably the oldest type of regulated rewriting mechanism, introduced \textcolor{black} {more than} 60 years ago by S. \'Abrah\'am \LV{in the very first edition of COLING, one of the premier venues of computational linguists} \cite{Abr65a,Abr65}.
\LV{Further applications can be found (e.g.) in \cite{RadChaKri98,RosWoo74,Sir69,Sti90,Wan78}
in such diverse areas as algorithmic learning, pattern matching or picture representation. Also in the context of bio-inspired computing, with the formalization of insertion-deletion systems, matrix grammars have been studied, see 
\cite{FerKupRam2018,FerKupRam2021,FerKupRam2021a,KupMah2016,PauZGZ2022,PetVer2012,VuFer2021a}, as the matrices can be viewed as small program fragments that can be assumed to exist in this context.}
It has been observed that context conditions in the form of appearance checks are necessary to obtain computational complete classes of matrix grammars with context-free core rules; see \cite{CreMay73,DasFerPau99,Fer84,HauJan94,Sal70,Sal72}.
However, not all variations of adding such appearance checks are known to be computationally complete, see \LV{the discussions in} \cite{Fer97a,FerSte99}.
Due to these subtleties, every variation of context conditions has to be studied carefully. This has been undertaken, e.g., in \cite{FerKupRam2024} for the concept of generalized forbidding grammars, studied in \cite{MedSve2003a,MedSve2005} where forbidding conditions are attached to matrices in the form of sets of forbidden strings\LV{, this way defining a formal restriction on semi-conditional matrix grammars~\cite{Pau85}}. 
Aspects of descriptional complexity, with a certain focus on nonterminal complexity, also have quite some tradition with matrix languages and their variations; see \cite{DasPau89,Feretal07,Pau84} and also many of the mentioned papers concerning insertion-deletion systems. 

In this paper, we propose a novel way to blend generalized forbidding and matrix grammars, where forbidding conditions are attached to individual rules in the  matrices as forbidden strings.
We first introduce our new grammatical mechanism formally in Sec\LV{tion}\SV{.}~\ref{sec:definitions}\LV{, including a survey of our results}.
\LV{In Section~\ref{sec:links-to-reg-rewr}, we shortly explain formal relations to three other forms of regulated rewriting. In Section \ref{sec:Geffert-NF}}\SV{Then}, we provide basic properties of two variations of Geffert normal forms \cite{Gef91a} that are central for obtaining our results (characterizing the family RE of recursively enumerable languages) that we present thereafter, grouped to reflect the two different simulation variations. \SV{Due to space restrictions, some proofs can be found in the long version only. }We present our main results of the paper in Sec\LV{tion}\SV{.} \ref{sec:MainResults} and conclude with Sec\LV{tion}\SV{.}~\ref{sec:conclusions}.

\LV{This paper is an extended version of our paper presented at DCFS 2025~\cite{FerKRV2025} including, in particular, full proofs of all claims, detailed explanations of the normal forms and also descriptions of the ideas about how we arrived at our results. As can be seen by inspecting the survey table~\ref{table-MfG-results}, we also improve on \textcolor{black}{three of the conference results at the expense of a much more extended (or completely different) argument: Theorem~7 and  Theorem~10 of~\cite{FerKRV2025} become obsolete because of Theorem~\ref{thm-25515} of this paper, while Theorem 12 of~\cite{FerKRV2025} is improved by Remark~\ref{rem-26933} in terms of the degree, the number of conditional rules and the number of conditional matrices. A \textcolor{black}{small number of} results
claimed in~\cite{FerKRV2025} had to be weakened, as issues have been discovered while explaining the arguments.} }

\SV{\section{Preliminaries}}
\LV{\section{Definitions and Survey of Results}}\label{sec:definitions}

\textcolor{black}{Throughout this paper, we are using standard formal language terminology as can be found in any textbook on formal languages \cite{DasPau89,MedZem2014a,Sal73}. Notably, we use $\emptyword$ to denote the empty word.}

A \emph{matrix forbidding grammar} $G=(N,T,M,S)$ is specified by a set $N$ of nonterminals, a set $T$ of terminals, a finite set $M$ of matrices and the start symbol~$S$.  
Matrices of length~$\ell$ in $G$ are of the form \SV{$m = [(A_1 \to x_1, f_1),\ldots,(A_\ell \to x_\ell,f_\ell)]$}\LV{$$m = [(A_1 \to x_1, f_1),\ldots,(A_\ell \to x_\ell,f_\ell)]$$} with  (for $1 \leq j \leq \ell$) $A_j \in N$, $x_j\in (N \cup T)^*$, where $f_j \in (N \cup T)^+\cup\{\emptyset\}$ is called a \emph{forbidden string} or \emph{forbidden context}.
A rule  $\textcolor{black}{j:}~(A_j\to x_j,f_j)$ \textcolor{black}{(with $j$ being the label of the rule)} in a matrix with $f_j\neq\es$ is called a \emph{conditional rule} {\color{black} and when $f_j =\emptyset$, the rule is unconditional (i.e., a normal context-free rule)}.  When all forbidden contexts are $\emptyset$ in a matrix~$m$, then~$m$ is \emph{unconditional} and is the same as a (context-free) matrix (without appearance checking). Otherwise, such a matrix is called a \emph{conditional matrix}. Abusing the notation, instead of $(A \to x, \emptyset)$, we write $A\to x$.

As with generalized forbidding grammars, we can apply a rule $\textcolor{black}{j:~}(A_j\to x_j,f_j)$ to a string $w$ if $f_j$ is no substring of~$w$ and if $A_j$ occurs in~$w$. If the rule~$\textcolor{black}{j}$  is applicable, we get a string~$w'$ from~$w$ by replacing exactly one occurrence of~$A_j$ in~$w$ by~$x_j$; we also write $w\leadsto_{\textcolor{black}j} w'$ then. 
Matrix~$m$\LV{ (as defined above)} is applicable on string~$w_0$ if for $j=1,\dots,\ell$, \LV{$(A_j\to x_j,f_j)$ can be applied on $w_{j-1}$, yielding as a result $w_j$, i.e., if }$w_{j-1}\leadsto_{\textcolor{black}{j}} w_j$;  finally, $w_\ell$ is the result of applying $m$ to~$w_0$, and we can denote this as $w_0\Rightarrow_m w_\ell$. \textcolor{black}{Also, we then refer to the rules within a matrix by numbering them in order, like $w_0\leadsto_{m.1}w_1\leadsto_{m.2}\cdots\leadsto_{m.\ell}w_\ell$, sometimes even omitting~$m$ if clear from the context.}  
We drop the subscripts altogether whenever they are clear from the context and also abuse the said notations slightly, e.g., say,  multiple rules in the same subscript.

With $\text{$\Rightarrow$}=\bigcup_{m\in M}\Rightarrow_m$, we can define $L(G)=\{x\in T^*\mid S\Rightarrow^* x\}$, where $\Rightarrow^*=\bigcup_{r\geq0}\Rightarrow^r$ is the reflexive-transitive closure of~$\Rightarrow$.

\LV{We consider the following measures of descriptional complexity of a matrix forbidding grammar:
\begin{enumerate}
    \item the \emph{degree}, which is the length of a longest forbidden string in the grammar;
    \item the number of  nonterminals,
    \item the number of conditional rules in all the matrices of length $\geq 1$,
    \item the number of conditional matrices of length $\geq 1$,
    \item the length of a longest matrix.
\end{enumerate}
This is carried over into our notation as follows:} 

$\mathrm{MF}(d;n,r,m,\ell)$ is the language family that can be described by matrix forbidding grammars of degree \SV{(i.e., longest length of a forbidden context) }of at most~$d$, with at most $n$ nonterminals, using at most $r$ conditional rules that are spread over at most $m$ conditional matrices, so that no matrix length is beyond~$\ell$. When a complexity measure cannot be bounded, this is denoted by~*. {\color{black} Note that we consider only the conditional rules and accordingly the conditional matrices for the measures.} A survey of computational completeness results is collected in 
Table~\ref{table-MfG-results-GNF}.

\begin{table}
    \begin{center}
    \scalebox{.8}{        \begin{tabular}{
        |p{1cm}|p{1.27cm}|p{1.18cm}|p{1.3cm}|p{1.2cm}|p{3.5cm}|\LV{p{1.5cm}|}}
\hline
Degree&$\#$ Non-terminals&$\#$ Conditional rules&$\#$ Conditional matrices&Max. Matrix Length&Reference\LV{&Geffert Normal Form}\\
\hline
1&*&*&*&2& \cite[Thm.\,2]{FerKupRam2024}\LV{&}\\\hline
2 & 5 & * &2& * &  \cite[Thm.\,20]{FerKupRam2024}  \LV{&}\\\hline
2 & 7 & 31 &8& 4 &  \cite[Thm.\,7]{FerKOR2022}  \LV{&}\\\hline 
2&8&12 & 6&3&  \cite[Thm.\,12]{FerKupRam2024} \LV{&}\\
\hline
\LV{2 & 20 & 54 &18& 3 & \cite[Thm.\,6]{FerKOR2022}  \LV{&}\\} 
\hline 
\hline
1&3&*&*&*&Thm.\,\ref{thm-13***}, \cite[Thm.\,13]{FerKRV2025} \LV{&}\\\hline
2&4&10&1&10& Thm.\,\ref{thm-2410110}
\LV{&$(3+1,1)$}\\\hline
2&5&5&1&5 &Thm.\,\ref{thm-25515} \LV{&$(4+1,1)$}\\\hline
2&5&5&1&6 & \cite[Thm.\,7]{FerKRV2025}\LV{&$(4+1,1)$}\\\hline
2&5&14&4&5&  \cite[Thm.\,10]{FerKRV2025}\LV{&$(3+1,1)$}\\\hline
2&6&7&2&4&Thm.\,\ref{thm-26724}, \cite[Thm.\,5]{FerKRV2025}\LV{&$(4+1,1)$}\\ \hline
2&6&9&3&3& Thm.\,\ref{thm-MF-26933}&\\\hline
2&7&6&2&3&Thm.\,\ref{thm-27623}, \cite[Thm.\,8]{FerKRV2025}\LV{&$(4+1,1)$}\\\hline
2&8&8&4&2 & Thm.\,\ref{thm-28842}\LV{&$(4+1,1)$}\\\hline
3&3&*&1&*& Thm.\,\ref{thm-33*1*} & $(3,1)$\\\hline
3 & 5 & 10 & 3 & 4& Thm.\,\ref{thm-351034}\LV{&$(3+1,1)$}
\\\hline
4 & 5 & 9 & 3 & 4& Thm.\,\ref{thm-45934}\LV{&$(3+1,1)$}
\\\hline
        \end{tabular}}
        \caption{RE characterizations of this paper, sorted by increasing degree and increasing number of nonterminals and finally number of conditional rules. For comparison, we included two results from \cite{FerKOR2022}, re-interpreted with Thm.~\ref{thm-gf-matrix-interpretation}, and \textcolor{black}{three} results from \cite{FerKupRam2024}, re-interpreted with Thm.~\ref{thm-gfm-matrix-interpretation}. All of these results but \textcolor{black}{the first two} are improved in this paper. We have also included precise references to the conference version~\cite{FerKRV2025} for the convenience of the reader. This also shows possible improvements or corrections by the present paper.}       \label{table-MfG-results-GNF}\label{table-MfG-results}
    \end{center}
\end{table}

\begin{toappendix}
\section{Links to Other Types of Regulated Rewriting}
\label{sec:links-to-reg-rewr}

Now, we describe more in detail relations to three other forms of regulated rewriting and how we could use these links to obtain first results for our newly introduced formalism.\footnote{These explanations were not contained in the conference version.}

\LV{\subsection{Connections to Generalized Forbidding Grammars}}
{\color{black} For generalized forbidding grammars, we refer to \cite{FerKupRam2024,MedSve2003a,MedSve2005}.}
\begin{theorem}\label{thm-gf-matrix-interpretation}
Each generalized forbidding grammar of size $(d,i,n,c)$ can be interpreted as a matrix forbidding grammar of the same degree~$d$, the same number~$n$ of nonterminals, with matrix length bounded by~$i$ and with at most~$c$ conditional matrices, so that we have at most $i\cdot c$ many conditional rules.
\end{theorem}
\begin{proof}
For every conditional rule $r=(A \to x, \{f_1,f_2,\ldots,f_i\})$ of a generalized forbidden grammar $G$, we will have the corresponding matrix forbidding grammar $G'$ whose matrix $m_r$ can be constructed as follows: 
\[m_r = [(A \to A, f_1), (A \to A, f_2), \ldots, (A \to A, f_{i-1}), (A \to x, f_i) ].\]
It is easy to see that if a generalized forbidden conditional rule $r$ is applicable to a string~$w$ in~$G$, then the matrix $m_r$ is also applicable to~$w$ in~$G'$, and vice versa, thus by induction, one can show that $L(G)=L(G')$ if we keep the same start nonterminal.
\end{proof}

Unfortunately, the results that can be obtained by the previous theorem are not very strong; we only put two of them in Table~\ref{table-MfG-results} for reasons of comparison; we marked them by putting the reference~\cite{FerKOR2022} to them. There, we allowed ourselves to look a bit closer so that we can still lower the count of conditional rules a bit in comparison to the general bound of Theorem~\ref{thm-gf-matrix-interpretation}. However, these results are not a real match to the ones obtained in this paper, when we consider them from the perspective of matrix forbidding grammars. 

\LV{\subsection{Connections to Generalized Forbidding Matrix}}

In this formalism, introduced in \cite{FerKupRam2024},  a set of forbidden strings is attached to each matrix and is checked before applying the whole matrix.
Similarly as before, we can first do all these checks and then apply the matrix rules.
In fact, one of the checks can be associated with the first rule in the original matrix.
This leads to the following general simulation result\textcolor{black}{, applications of which are listed in Table~\ref{table-MfG-results}}.

\begin{theorem}\label{thm-gfm-matrix-interpretation}
Let $G'$ be a generalized forbidding matrix grammar of size $(d',i',n',\linebreak[4]m',l')$, where the parameters (from left to right) denote, respectively,  $(i)$ the maximum length of strings in the forbidding sets, $(ii)$ the maximum cardinality of the forbidding sets, $(iii)$ the number of nonterminals, $(iv)$ the number of conditional matrices and, $(v)$ the maximum length of a matrix.
The generalized forbidding matrix grammar $G'$ of size $(d',i',n',m',l')$ can be viewed as a matrix forbidding grammar of size $(d;n,r,m,l)$ where $d=d'$, $n=n'$, $m=m'$, $r \leq i' \times m'$ and $l \leq i'+l'-1$.
\end{theorem}

\color{black}
\begin{remark}\label{rem-26933}
The general bounds as given in the preceding theorem are really worst-case scenarios and they could look much better in concrete cases. For instance, let us consider the proof of Theorem~18 of \cite{FerKupRam2024}.
It is based on yet another normal form for type-0 grammars not further studied in this paper, but it is only important at this stage to know that the simulating generalized forbidding matrix grammar $G'$ of size $(2,3,6,3,3)$ with the six nonterminals $\startsymbol,\startaux,0,1,0',\#$, the start symbol $\startsymbol$, several context-free rules (interpreted as unconditional single-rule matrices) and the following three matrices:
\begin{enumerate}
    \item $[(1\to\#),(1\to\#),(1\to\#),\{\#0',0\#,\startaux\}]$,
    \item $[(0\to\#),(0'\to\#),\{\#1,1\#,\startsymbol\}]$,
    \item $[(\#\to\emptyword),\{0,0',1\}]$.
\end{enumerate}
The first two matrices are designed to simulate (together) the two shrinking rules $01\#110'\to\#$ and $011\#10'\to\#$. Namely, when applied to either of the subwords $01\#^k110'$ or $011\#^k10'$, the first matrix would yield $0\#^{k+3}0'$, while the second one derives $\#^{k+5}$. In other words, the simulating sentential forms differ from the ones corresponding to the originally considered type-0 grammar (in this specific normal form) in that they contain a substring of the form $\#^\ell$ (for some $\ell>0$) instead of a single occurrence of~$\#$. At the very end, the last matrix could remove all occurrences of~$\#$.
This also explains the center of the sentential forms we are interested in: on the left, a string from $\{0,1\}^*$ can be added, and on the right, a string from $\{0',1\}^*T^*$, where $T$ is the terminal alphabet. The standard construction addressed in the previous theorem would lead to the following conditional matrices of the corresponding matrix forbidden grammar:
\begin{enumerate}
    \item $[(1\to1,\#0'),(1\to1,0\#),(1\to\#,\startaux),(1\to\#),(1\to\#)]$,
    \item $[(0\to0,\#1),(0\to0,1\#),(0\to\#,\startsymbol),(0'\to\#)]$,
    \item $[(\#\to\#,0),(\#\to\#,0'),(\#\to\emptyword,1)]$.
\end{enumerate}
Looking a bit closer at the possible sentential forms that we consider, we see that we can easily save on the length of the first two matrices by replacing them by the following ones:
\begin{enumerate}
    \item $[(1\to\#,\#0'),(1\to\#,0\#),(1\to\#,\startaux)]$,
    \item $[(0'\to\#,\#1),(0\to0,1\#),(0\to\#,\startsymbol)]$.
\end{enumerate}
From the arguments above, we can conclude that a matrix forbidding grammar of size 
$(2;6,9,3,3)$ can simulate a generalized forbidding matrix grammar of size $(2,3,6,3,3)$ which in turn describes all the RE languages by \cite{FerKupRam2024}; stated as Theorem \ref{thm-MF-26933}. This is in fact an improvement over the conference version in \cite[Thm.\,12]{FerKRV2025}. This also shows that it can be worthwhile looking at earlier results on generalized forbidding matrix grammars.
\end{remark}

\color{black}
\begin{theorem} \label{thm-MF-26933}
    $\mathrm{RE}=\mathrm{MF}(2;6,9,3,3)$. \qed 
\end{theorem}
\LV{\subsection{Connection to Graph-Controlled Grammars}}
Graph-controlled grammars \cite{Feretal07} could be seen as one of the really basic mechanisms in regulated rewriting. 

\paragraph{Definition of Graph-Controlled Grammars.}
We recall the definitions as given in~\cite{Feretal07}.
A\textit{\ context-free graph controlled grammar }is a construct 
\begin{equation*}
G_{C}=\left( N,T,\left( R,L_{in},L_{fin}\right) ,S\right) ;
\end{equation*}%
$N$ and $T$ are alphabets of nonterminal and terminal symbols\textit{,}
respectively, with $N\cap T=\emptyset $; $S\in N$ is the start symbol; $R$
is a finite set of rules $r$ of the form $\left( l\left( r\right) :p\left(
l\left( r\right) \right) ,\sigma \left( l\left( r\right) \right) ,\varphi
\left( l\left( r\right) \right) \right) $, where $l\left( r\right) \in
Lab\left( G_{C}\right) $, $Lab\left( G_{C}\right) $ being a set of labels
associated (in a one-to-one manner) to the rules $r$ in $R$, $p\left(
l\left( r\right) \right) $ is a context-free production over $\left( N\cup
T\right) ^{\ast }$, $\sigma \left( l\left( r\right) \right) \subseteq
Lab\left( G_{C}\right) $ is the \textit{success field }of the rule $r$, and $%
\varphi \left( l\left( r\right) \right) $ is the \textit{failure field} of
the rule $r$; $L_{in}\subseteq Lab\left( G_{C}\right) $ is the set of
initial labels, and $L_{fin}\subseteq Lab\left( G_{C}\right) $ is the set of
final labels. For $r=\left( l(r):p\left( l\left( r\right) \right) ,\sigma
\left( l\left( r\right) \right) ,\varphi \left( l\left( r\right) \right)
\right) $ and $v,w\in \left( N\cup T\right) ^{\ast }$ we define $\left(
v,l\left( r\right) \right) \Longrightarrow _{G_{C}}\left( w,k\right) $ if
and only if

\begin{itemize}
\item \textbf{either} $p\left( l\left( r\right) \right) $ is applicable to $%
v $, the result of the application of the production $p(l(r))$ to $v$ is $w$%
, and $k\in \sigma \left( l\left( r\right) \right) $,

\item \textbf{or }$p\left( l\left( r\right) \right) $ is not applicable to $%
v $, $w=v$, and $k\in \varphi \left( l\left( r\right) \right) $.
\end{itemize}

\noindent The language generated by $G_{C}$ is%
\begin{equation*}
\begin{array}{lll}
L\left( G_{C}\right) = & \{w\in T^{\ast }\mid & \left. \left(
w_{0},l_{0}\right) \Longrightarrow _{G_{C}}\left( w_{1},l_{1}\right)
\Longrightarrow _{G_{C}}\dots \left( w_{k},l_{k}\right) ,\ k\geq 1,\right.
\\ 
&  & \left. w_{j}\in \left( N\cup T\right) ^{\ast }\ \mathrm{and}\ l_{j}\in
Lab\left( G_{C}\right) \ \mathrm{for}\ 0\leq j\leq k,\right. \\ 
&  & \left. w_{0}=S,\ w_{k}=w,\ l_{0}\in L_{in},\ l_{k}\in L_{fin}\right\} .%
\end{array}%
\end{equation*}%
If the failure fields $\varphi \left( l\left( r\right) \right) $ are empty
for all $r\in R$, then $G_{C}$ is called a \textit{graph-controlled grammar
without appearance checking.} A nonterminal symbol $A\in N$ is said to be
used \textit{in the appearance checking mode}, if there exists at least one
production of the form $A\rightarrow \alpha $, $\alpha \in \left( N\cup
T\right) ^{\ast }$, such that for some $r\in R$ with $p\left( l\left(
r\right) \right) =A\rightarrow \alpha $ the failure field $\varphi \left(
l\left( r\right) \right) $ is not empty.

Corollary~6 from~\cite{Feretal07} shows that each recursively enumerable language can be generated by a matrix grammar (with appearance checking) with at most three nonterminals. We adapt the corresponding proof to show \LV{the next theorem}\SV{Theorem~\ref{thm-13***} that we now restate for the convenience of the reader}.

\SV{\smallskip \noindent\emph{Each recursively enumerable language can be generated by a matrix forbidding grammar with at most three nonterminals and with degree one.} \smallskip}

\LV{\begin{theorem}\label{thm-13***}
Each recursively enumerable language can be generated by a matrix forbidding grammar with at most three nonterminals and with degree one. 
\end{theorem}}

Notice that this is not a completely trivial corollary of the cited result of~\cite{Feretal07}, because appearance checking is similar to forbidden strings as context, but it is not the same. Namely, if a rule of a matrix can be applied in appearance checking mode, then this means that the rule application can be skipped if the rule is not applicable. In matrix forbidding grammars, conditions are attached to matrix rules so that only matrix forbidding grammars of degree~1 can be directly interpreted as matrix grammars with appearance checking by adding a special failure nonterminal~$F$ that can never derive a terminal string (usually guaranteed by not having any rule with left-hand side~$F$) and by inserting a rule $B\to F$ before the rule $A\to \alpha$ if the forbidden context $B$ was attached to  $A\to \alpha$. This can be also seen as an explanation of how matrix grammars with appearance checking work. However, there is no direct interpretation of matrix forbidding grammars of higher degree in terms of matrix grammars with appearance checking.
In contrast to the results that we will present afterwards, here we do not get any bounds on other grammar parameters.
\end{toappendix}

\begin{toappendix}
\begin{proof}  \SV{(of Theorem~\ref{thm-13***})} Let $L\subseteq T^*$ be a recursively enumerable language.
    By Theorem~4 of \cite{Feretal07}, there exists a graph-controlled grammar 
\begin{equation*}
G_{C}=\left( \left\{ A,B\right\} ,T,\left( R,\left\{ i\right\} ,\left\{
f\right\} \right) ,A\right)
\end{equation*} 
with $L\left( G_{C}\right) =L$. We construct an equivalent
matrix forbidding grammar~$G_M$ as follows. Let~$C$ be a new nonterminal, which also serves as the new start symbol. Assume $Lab\left( G_{C}\right) =\left\{
j\mid 2\leq j\leq g\right\} $ as well as $i=2$ and $f=g$. 
We denote a sequence of $k$ equal productions $p$ in a matrix by $\left(
p,\right) ^{k}.$ The new nonterminal~$C$ serves as a unary counter of the current component label of the simulated graph-controlled grammar.
The matrix forbidding grammar~$G_M$ contains the following matrices:
\begin{enumerate}
    \item $\left[ C\rightarrow A,(A\rightarrow
CCA,C)\right] $ is the start matrix;
\item $\left[ \left( C\rightarrow \lambda ,\right) ^{l}(Y\rightarrow YC^{m},C),X\rightarrow \alpha \right] $
for $\left( l:X\rightarrow \alpha ,\sigma \left( l\right) ,\varphi \left(
l\right) \right) \in R$ with $X,Y\in \left\{ A,B\right\} ,$ $\alpha \in
\left( \left\{ A,B\right\} \cup T\right) ^{\ast },$ and $m\in \sigma \left(
l\right) ;$
\item $\left[ \left( C\rightarrow \lambda ,\right) ^{l-1}(C\rightarrow
\lambda ,X),(Y\rightarrow YC^{m}, C)\right] $
for $\left( l:X\rightarrow \alpha ,\sigma \left( l\right) ,\varphi \left(
l\right) \right) \in R$ with $X,Y\in \left\{ A,B\right\} ,$ $\alpha \in
\left( \left\{ A,B\right\} \cup T\right) ^{\ast },$ and $m\in \varphi \left(
l\right) ;$
\item $[(C\to\lambda,)^{g-1}C\to\lambda]$ is the final matrix.
\end{enumerate}
The proof of correctness is nearly literally the same as that of \cite[Cor. 6]{Feretal07} and hence omitted, apart from pointing the reader to the fact that each matrix assumes that at least one occurrence of~$C$ is present in the current sentential form in order to be successfully applied. Hence, after applying the final matrix successfully, all occurrences of~$C$ are deleted and hence no further matrices can ever be applied. Therefore, only if this was the last matrix ever applied, we can arrive at a terminal string. 
\end{proof}
\end{toappendix}

\LV{\section{Useful Properties of Geffert Normal Forms}
\label{sec:Geffert-NF}}

According to \cite{Gef91a}, a  type-$0$ grammar $(N,T,P,S)$ is said to be \emph{in $(4,1)$-Geffert normal form (GNF)} if it has exactly four nonterminals $S,A,B,C$ {\color{black}and it has} context-free rules with {\color{black}the start symbol~$S$} as its left-hand side and a single non-context-free erasing rule of the form $ABC\to \l$. {\color{black} More specifically, the context-free rules are of the form 
\begin{enumerate}
    \item $S \to uSv$ or $S \to uv$ with $u \in \{A,AB\}^+$ and $v \in \{BC,C\}^* \cup T$, \item If $S\to uSv$ is a rule of~$G$ and $v \in \{BC,C\}^*$, then also $S\to uv$ is, and 
    \item whenever $S\to w$ is a context-free rule of~$G$ such that~$S$ does not occur in~$w$, then there are $u \in \{A,AB\}^+$ and $v \in \{BC,C\}^*$ with $w=uv$ and the rule $S\to uSv$ being a rule of~$G$.
\end{enumerate}
} The derivation occurs in two phases. In Phase 1, only the context-free rules are applied and this phase ends by applying {\color{black}a rule $S \to uv$ with $u \in \{A,AB\}^+$ and $v \in \{BC,C\}^*$}. In Phase 2, the only non-context-free rule $ABC \to \lambda$ is applied repeatedly.

The following properties hold for  $(4,1)$-GNF grammars and are used in proofs later:
\begin{enumerate}
\item If $S\Ra^*w$, then $w\in \{A,AB\}^*\{S,ABC,\l\}(\{C,BC\}\cup T)^*$.
\item No sentential form derivable in the grammar 
contains\LV{ any of the substrings $CA$ or $BBB$}\SV{ substrings $BBB$ or $CA$ (in fact, after any $C$ no $A$ can occur)}. 
\item If $S\Ra^*w$, with $w=w't$, where $w'\in\{A,B,C\}^+$ \textcolor{black}{with $|w'|_A>0$, $|w'|_C>0$} and $t\in (T\{C,BC\}^*)^*$, then $w'$ contains exactly one occurrence from $\{ABC,AC,ABBC\}$ as a substring. We refer to this substring as the \emph{central part} of $w$, while we call $t$ the \emph{terminal suffix}. \begin{enumerate}
    \item Only with $ABC$ as central part, possibly $w'\Ra^*\l$ as intended in a  derivation that yields a terminal string. \item Also only with $t\in T^*$, a terminal string could be produced. \item If $w$ contains a substring from $\{A,B\}T$, the derivation is blocked.
    \end{enumerate}
\item Again, the derivation proceeds in two phases, the first one {\color{black} (Phase 1)} splits into two stages. Only in Phase 2, a central part  will appear. Until then, $S$ separates the central part. To the right of $S$, some string~$x$ from $(T\cup \{C,BC\})^*$  is situated, ending with a terminal suffix
$t\in (T\{C,BC\}^*)^*$ {\color{black} such that $x=vt$ with $v\in \{C,BC\}^*$}.
\end{enumerate}

In particular, when simulating derivations  of this kind of normal form with grammars that rely on forbidding strings, the problem is that we cannot really test if the terminal suffix consists of terminal symbols only. The easiest way to resolve this problem is to explicitly split the first two stages by using a new additional start symbol $S'$ as discussed in the following result. As we somewhat artificially introduce another nonterminal, we call this variation \emph{$(4+1,1)$-GNF}.
\textcolor{black}{The following result can be easily derived from a type-0 grammar in $(4,1)$-GNF as proven to exist by Geffert.}

\begin{theorem} \label{thm-4+1-generateRE}
{\color{black}Any recursively enumerable language~$L$ can be described by some} type-0  grammar $G=(N,T,\SV{\linebreak[3]} P,\startsymbol)$  where $N = \{\startsymbol,\startaux,A,B,C\}$  and its rules can be classified to belong to one of the following groups:
\LV{\begin{itemize}
    \item \emph{context-free terminal-generating}: $\startsymbol\to u\startsymbol{}a$, with $u\in\{A,AB\}^+$ and $a\in T$;
    \item \emph{context-free no-terminal-generating}: $\{\startsymbol{}\to u\startaux{}v,\startaux{}\to u\startaux{}v\}$, with $u\in\{A,\linebreak[3] AB\}^+$ and $v\in\{C,BC\}^*$;
    \item \emph{context-free transient}: $\startaux{}\to \emptyword$; and
    \item \emph{non-context-free deleting}: $ABC\to\emptyword$.
\end{itemize}}
\SV{(a) \emph{context-free terminal-generating}: $\startsymbol\to u\startsymbol{}a$, with $u\in\{A,AB\}^+$ and $a\in T$; (b) \emph{context-free no-terminal-generating}: $\{\startsymbol{}\to u\startaux{}v,\startaux{}\to u\startaux{}v\}$, with $u\in\{A,AB\}^+$ and $v\in\{C,BC\}^*$; (c) \emph{context-free transient}: $\startaux{}\to \emptyword$;  and (d) \emph{non-context-free deleting}: $ABC\to\emptyword$.}
\color{black}Such a grammar~$G$ is also  said to be \emph{in $(4+1,1)$-GNF}.
\end{theorem}

There are some slight differences to the construction given by Geffert in~\cite{Gef91a}. First, Geffert did not differentiate between $\startsymbol$ and~$\startaux$; he only mentioned one symbol, say, $S$, instead; then, he had to use  \textcolor{black}{rules of the form  $S\to uv$ in the second stage of Phase~1 to transition into Phase~2}. He could prove that a possible mixture of context-free terminal-generating
\textcolor{black}{rules of the form $S\to uSa$ with $a\in T$} and context-free no-terminal-generating rules \textcolor{black}{of the form $S\to uSv$ with $v\in \{C,BC\}^*$} does no harm, as such unintended derivations will not terminate.
However, in our simulations, we cannot control this, so that we will always have both $\startsymbol$ and $\startaux$ in the grammar that we are going to simulate. This explains why we introduced the notation `$(4+1,1)$-GNF grammar' (in~\cite{FerKupRam2024})\LV{\footnote{In fact, there are some slight differences between the $(4+1,1)$-GNF grammar introduced in~\cite{FerKupRam2024} compared to the one of this paper, but the explanations provided here should suffice to show that both definitions are equivalent.}} as opposed to $(4,1)$-GNF (which should mean the variation where $4$ nonterminals $S,A,B,C$ are used and one non-context-free deletion rule $ABC\to\emptyword$ in order to describe any recursively enumerable language): We seemingly artificially have to add one more nonterminal. However, this is essential to ensure the correctness of our simulations. Notice one more technical detail: The rules  $S\to uSa$, $S\to uSv$, $S\to uv$ proposed by Geffert guarantee that after removing the symbol~$S$, as $u$ is non-empty, the sentential form starts with some non-empty string over $\{A,B\}$. The same property is guaranteed by our proposal. \SV{Due to these (informal) arguments, the following statement is true. }

By the very structure of the rules, we have to apply the context-free rules first in Phase~1 and then the (only) non-context-free rule (multiple times) in Phase~2. More precisely in Phase~1, we must apply context-free terminal-generating rules in its first stage, having the start symbol~$\startsymbol{}$ appear both on the left-hand and on the right-hand side of the rules, always adding a terminal symbol to the right end of the sentential form, then switching into the second stage\LV{ of Phase~1} by applying a transition rule of the form $\startsymbol{}\to u\startaux{}v$. 
Notice that the presence of $C$ in a  sentential form (derivable from the start symbol) will happen only when a transition rule has been applied and when $C$ appears in the derived string, the start symbol~$\startsymbol$ disappears from the derivation.  In order to enter Phase~2, the context-free transient rule has to be applied to make the non-context-free rule applicable. \LV{In summary, Phase 2 is characterized by the absence of $\startsymbol, \startaux$.}

\begin{proposition}\label{prop:4+1,1-phase-2-charac}
Let  $G=(N,T,P,\startsymbol)$ be a  $(4+1,1)$-GNF grammar. Let $v\in N^+T^*$ be a sentential form of~$G$ such that $\startsymbol\Ra^*v\Ra^*w$ for some $w\in T^*$. Then, $v$ is a sentential form derivable in Phase~2 \LV{if and only if}\SV{iff} $v$ contains~$C$ and $\startaux$ does not occur in~$v$. \LV{Moreover, t}\SV{T}hen\SV{,}\LV{ we have} $v=v't$ for some $v'\in\{A,AB\}^*\{C,BC\}^*$ and $t\in T^*$.
\end{proposition}

\begin{proof}
Assume $v\in N^+T^*$ is found in Phase~2. As the nonterminals $\startsymbol,\startaux$ are indicative for Phase~1, $\startaux$ is not present in~$v$. Moreover, $v=v't$ with $v'\in N^+$ and  $t\in T^*$, i.e., $v'\in\{A,AB\}^*\{C,BC\}^*$ as can be easily seen by induction. As $v\notin T^*$, $v\neq w$ for any terminal string that is derivable from~$v$ (this terminal string~$w$ is in fact unique if existent, i.e., $w=t$, but this does not matter here). But in order to derive $w$ using the only non-context-free rule $ABC\to\emptyword$, clearly $v$ must contain at least one occurrence of~$C$.

Conversely, if  $v\in N^+T^*$ does not contain~$\startaux$, then $v$ is encountered either in Stage~1 of Phase~1 or in Phase~2. However,  the context-free terminal-generating rules will never produce any occurrence of~$C$, so that the presence of~$C$ in~$v$ makes it clear that $v$ is found only in Phase~2.
\end{proof}

Let us briefly look what might happen in Phase~2 at the ``boundary'' between the prefix from $\{A,AB\}^*$ and the nonterminal suffix from $\{C,BC\}^*$: By the form of these prefixes and suffixes, the ``interface'' between them can only be of the forms $ABC,ABBC,AC$. Let us call these strings \emph{centers} in the following. Only the first center is `good' as the non-context-free rule $ABC\to\emptyword$ is applicable. As the situation of the centers is unique, i.e., there will be only at most one center in any derivable sentential form, the derivation is stuck if the centers $ABBC$ or $AC$ are found. To be more parsimonous, further looking at possible subwords, one sees that even the presence of the subword $BB$ is indicative for a failed derivation. However, there is one further intricacy that needs to be observed: it could be that a derived sentential forms~$w$ does not contain any center and still is not a terminal word. This means that $w\in (\{A,AB\}^+\cup \{C,BC\}^+)T^*$. In this case, our simulation must make sure that no continuation is possible.

To prove our main results on the computational completeness of matrix forbidding (MF) grammars, we need another enhanced variant of a normal form as derived by Geffert in~\cite{Gef91a}. 
We are now describing a variant of a normal form that was originally introduced to prove that 3 nonterminals are sufficient to generate any recursively enumerable language by a type-0 grammar. It can be proved very similarly to Theorem~\ref{thm-4+1-generateRE}\textcolor{black}{, starting from a grammar in $(3,1)$-GNF} {\color{black} which is another variant of Geffert normal form, 
wherein the only non-context-free rule is $ABBBA \to \emptyword$, and the terms $u$, $v$ of the rules $S\to u(S)v$ are in $\{AB,ABB\}^+$, or in $\{BA,BBA\}^* \cup T$, respectively. The possible centers are $S$ or $ABBA$ or $ABBBA$ or $ABBBBA$.}

\begin{theorem}
\label{thm-3+1-generateRE}
{\color{black}For each recursively enumerable language~$L$, there exists a }type-0 grammar $G=(N,T,P,\startsymbol)$, where $N = \{\startsymbol,\startaux,A,B\}$ and its rules can be classified to belong to one of the following groups:
\begin{itemize}
    \item \emph{context-free terminal-generating}: $\startsymbol\to u\startsymbol{}a$, with $u\in\{AB,ABB\}^+$ and $a\in T$;
    \item \emph{context-free no-terminal-generating}: $\{\startsymbol{}\to u\startaux{}v,\startaux{}\to u\startaux{}v\}$, with $u\in\{AB,\linebreak[3]ABB\}^+$ and $v\in\{BA,BBA\}^*$;
    \item \emph{context-free transient}: $\startaux{}\to \emptyword$; and
    \item \emph{non-context-free deleting}: $ABBBA\to\emptyword$.
\end{itemize}
\color{black}Such a grammar~$G$ is also said to be \emph{in $(3+1,1)$-GNF}.
\end{theorem}

This normal form uses less nonterminals than $(4+1,1)$-GNF, but it also offers less structure (e.g., a characterization result of Phase~2 as in Proposition~\ref{prop:4+1,1-phase-2-charac} is not possible) and some tests are more complicated here. However, for each derivable sentential form~$v$ that does not contain $\startsymbol,\startaux$, we have $v=v't$ for some $v'\in\{AB,ABB\}^*\{BA,BBA\}^*$ and $t\in T^*$. More precisely, we can describe the language \textcolor{black}{$L_{(3+1,1)}$ of all potential} sentential forms as follows. 
\begin{equation}\label{eq:(3+1,1)-GNF}
    L_{(3+1,1)}=(\{AB,ABB\}^*\{\startsymbol\}\cup \{AB,ABB\}^*\{\startaux,\emptyword\}\{BA,BBA\}^*) T^*
\end{equation}
\textcolor{black}{This means that for any $(3+1,1)$-GNF grammar $G=(N,T,P,\startsymbol)$, any $w\in (N\cup T)^*$ with $S' \Rightarrow^*w$ is contained in $L_{(3+1,1)}$.}
Again, we can have the notion of a \emph{center}, this time referring to strings of the form $ABBA$, $ABBBA$ and $ABBBBA$. Notice that only the second form is the intended `good' one \LV{(it is the only one that can yield a terminal string according to the proof of the more traditional $(3,1)$-GNF as given by Geffert in \cite{Gef91a})} and it can be formed in two ways: $AB\cdot BBA$ and $ABB\cdot BA$.
Also, the first possibility of $ABBA$ is particularly awkward, because once this type of `center' has been produced, the position of the center has become undetectable, as this substring can occur multiple times in the sentential form, while the other two centers are unique if they exist. 

At one point, we also use the more traditional $(3,1)$-GNF. Then, there is no distinction between $\startsymbol$ and $\startaux$ anymore, they are merged into a single nonterminal~$S$. In addition, we again have rules of the form $S\to uSv$ and $uv$ and no direct deletion rule of the nonterminal~$S$. 
This carries with it the disadvantage that \textcolor{black}{a derivable sentential form~$v$ that does not contain $S$ only satisfies} $v\in\{AB,ABB\}^*(T\cup \{BA,BBA\})^*$.  

\section{Main Results}\label{sec:MainResults}
\LV{We structure our presentation by differentiating between the different normal forms for type-0 grammars that we are using in our simulations. }{\color{black}{We consider a type-0 grammar (i) in $(4+1,1)$-GNF for the proofs of Theorems \ref{thm-26724}, \ref{thm-28842}, \ref{thm-25515} and \ref{thm-27623}, (ii) in $(3+1,1)$-GNF for the proofs of Theorems \ref{thm-2410110},  \ref{thm-45934}, \ref{thm-351034} and (iii) in $(3,1)$-GNF for the proof of Theorem \ref{thm-33*1*}. It is interesting to note that the degree of all the matrix forbidding grammars using $(4+1,1)$-GNF is two. Contrastingly, the degree of the matrix forbidding grammars using $(3+1,1)$-GNF are different, specifically, $2,3,4$.} }

\LV{In general, we will interpret context-free rules of the simulated grammar as singleton matrices without any checks. \textcolor{black}{We will not mention this formally in the proofs below.}
Therefore, our focus will be on describing how the non-context-free rules are simulated by matrix forbidding grammars using as little resources as possible.}

\LV{\subsection{Computational Completeness using $(4+1,1)$-GNF}}

\begin{theorem}\label{thm-26724}
$\mathrm{RE}=\mathrm{MF}(2;6,7,2,4)$. 
\end{theorem}

\begin{proof}We simulate a type-0 grammar{\color{black} ~$G=(N,T,P,S')$ in $(4+1,1)$-GNF as described in Theorem~\ref{thm-4+1-generateRE}, i.e., $N=\{\startsymbol,\startaux,A,B,C\}$. 
We now describe a matrix forbidding grammar $G'=(N',T,M,\startsymbol)$, where $N'=N\cup \{ \$\}$ (i.e., we are using an additional nonterminal $ \$ \in (N'\setminus N)$) and  the set of matrices $M$ contains singleton unconditional matrices for each context-free rule of~$G$ along with the following matrices to simulate the only non-context-free rule $ABC \to \l$.} The idea is to `re-cycle' the nonterminal symbol~$\startsymbol$ of~$G$ within~$G'$.
\begin{eqnarray*}
m1&=&[(A\to A,\$), (B\to \$,BB),(C \to \startsymbol,\startaux),(\startsymbol\to\emptyword,\$C)], \\
m2&=&[(A\to \startsymbol,\$A), (\startsymbol \to \emptyword, A\$),(\$\to \emptyword,C\$)]\,.
\end{eqnarray*}    
\LV{Why is the re-cycling idea correct? 
Notice that we cannot start any of the matrices while we are simulating the first stage of Phase 1 of the GNF grammar, when the nonterminal $\startsymbol$ is present, because we are checking for the presence of~$C$ in matrix $m1$, a nonterminal which is introduced only in the second stage of Phase 1; also, we are checking for the presence of~$\$$ in $m2$ which must have been introduced before by applying $m1$, which again is blocked in the first stage of Phase 1 of the GNF grammar.}

The intended derivation is:
\[\alpha ABC\beta t\Rightarrow_{m1} \alpha A\$ \beta t\Rightarrow_{m2}\alpha \beta t. \]
\noindent What could go wrong in this simulation? As usual, we analyze a sentential form~$w$ that is derivable both in~$G$ and in~$G'$, i.e., $w=\alpha \gamma \beta t$ by Proposition~\ref{prop:4+1,1-phase-2-charac} (note that $\startaux$ must be absent and $C$ present when applying $m1$ and that $\$$ is absent so that $m2$ is inapplicable), where $\gamma\in\{ABC,AC,ABBC\}$ is the center.
First, the possibly bad center $ABBC$ is caught by the substring check $BB$ in $m1$, hence we do not consider this anymore.

\textcolor{black}{Let us focus on the possible occurrences of~$B$ turned into~$\$$ by the second rule of~$m1$; consider $w\leadsto_{m1.2}w'=x\$y$. By the structure of the encodings, one sees that in~$w$, either a~$C$ or an~$A$ would be to the right of this~$B$-occurrence, i.e., $y$ starts with~$C$ or with~$A$. 
\\
(a) If $y$ starts with $C$, then  $y=Cy'$ is a suffix of $C\beta t$ and we must see $w'\leadsto_{m1.3} x\$\startsymbol y' $ to survive the forbidden context check in the last rule. Then, $w'\Ra_{m1}x\$ y' $. The presence of $\$$ prevents re-applying $m1$. 
Now, consider applying $m2$: If $x$ ends with~$A$, then the check in the second rule of $m2$ enforces that the suffix~$A$ of~$x$ is first turned into~$\startsymbol$ and then deleted; afterwards, the unique occurrence of $\$$ is deleted, which correctly simulates $ABC\to\emptyword$ altogether. If~$x$ ends with~$C$, then the derivation is blocked by the context check $C\$$ of $m2.3$. 
\\
(b) If $y$ starts with~$A$, then $x$ is a prefix of $\alpha$ and we did not choose to replace the~$B$ in the center or right to it. Again, after applying~$m1$, i.e., $w\Ra_{m1}w'$, we cannot re-apply $m1$ due to the presence of~$\$$. When trying to apply $m2$ instead, the presence of $\$A$ will block the derivation.}

\LV{Therefore, only the intended derivation is possible, correctly simulating an application of $ABC\to\emptyword$.} By induction \textcolor{black}{on the number of derivation steps of~$G'$}, we can conclude that\LV{ the simulating grammar}~$G'$ will (only) generate $L(G)$.
\end{proof} 

\begin{remark}\label{rem-28632}\color{black}
Notice that in the conference version, we have claimed that
$\mathrm{RE}=\mathrm{MF}(2;8,6,3,2)$.
However, with our earlier construction, based on the three matrices \begin{eqnarray*}
m1 &=& [(C\to \#_1,\#_2),(A\to \#_2,\startaux)]\\
m2 &=& [(B\to\$\$,BB),(\#_1\to\#_2,\$C)]\\
m3 &=& [(\#_2\to\emptyword,A\$),(\$\to\emptyword,\$A)]\,,
\end{eqnarray*}
a malicious derivation was possible. Namely, with the invalid center $AC$ in the following word $ABACBC$, we have 
\[ABACBC\Rightarrow_{m1} AB\#_2CB\#_1 \Rightarrow_{m2} AB\#_2C\$\$\#_2 \Rightarrow_{m3} ABC\$\#_2 \Rightarrow_{m3} ABC\,.\]
The problem here is that the matrices do not check for the context $C\$$, which should be forbidden. In order to fix this issue, we have to introduce one additional matrix in the following construction.
\end{remark}

\begin{theorem}\label{thm-28842}
\color{black}$\mathrm{RE}=\mathrm{MF}(2;8,8,4,2)$.
\end{theorem}

\begin{proof}
Again, we simulate a type-0 grammar $G=(N,T,P,\startsymbol)$ in $(4+1,1)$-GNF\LV{ as described in Section~\ref{sec:Geffert-NF}, i.e., $N=\{\startsymbol,\startaux,A,B,C\}$}. 
We now describe a matrix forbidding grammar $G'=(N',T,M,\startsymbol)$, where $N'=N\cup \{\#_1, \#_2, \$\}$ (i.e., we are using the additional three nonterminals $\{\#_1,\#_2,\$\}=N'\setminus N$) and  the set of matrices $M$ contains singleton unconditional matrices for each context-free rule of~$G$.
\LV{We propose the following binary matrices to}\SV{The following matrices} simulate $ABC\to\emptyword$:\color{black}
\begin{eqnarray*}
m1 &=& [(C\to \#_1,\#_2),(A\to \#_2,\startaux)]\\
m2 &=& [(B\to\$\$,BB),(\#_1\to\#_2,\$C)]\\
m3 &=& [(\$\to\emptyword,A\$),(\$\to\emptyword,\$A)]\\
m4 &=& [(\#_2\to\emptyword,C\#_2),(\#_2\to\emptyword,\$)]
\end{eqnarray*}

The intended simulation of $ABC\to\emptyword$ is
\begin{eqnarray*}\alpha ABC \beta t &\Ra_{m1}&\alpha  \#_2B\#_1\beta t \Ra_{m2}\alpha \#_2\$\$\#_2 \beta t \Ra_{m3}\alpha \#_2\#_2 \beta t \\ &\Ra_{m4}&  \alpha \beta t\,.   
\end{eqnarray*}

By an easy induction on the number of derivation steps of~$G$, this proves that $L(G)\subseteq L(G')$.

Let us now consider a string~$w$ that is derivable both in $G$ and in~$G'$.
As $m2,m3,m4$ check for the presence of some nonterminal from $N'\setminus N$ and as $m1$ checks the presence of $C$ as well as the absence of $\startaux$, by Proposition~\ref{prop:4+1,1-phase-2-charac}, we can apply these matrices only to strings~$w$ that can occur during Phase~2 of~$G$. 
Also, we can assume that $w\notin T^*$ (then, no further derivations are possible in either of the grammars) and that both $A$ and $C$ are present in~$w$ (otherwise, no matrix would be applicable, as in particular applying $m1$ requires the presence of both nonterminals \textcolor{black}{and the matrices $m2,m4$ expect symbols introduced by $m1$ while $m3$ expects a symbol introduced by $m2$}).
Hence, 
we consider a string of the form $w=xyzt$ with a prefix $x\in \{A,AB\}^*$, a center $y\in\{ABC,ABBC,AC\}$, a nonterminal string $z\in\{BC,C\}^*$ and a terminal string $t\in T^*$. We now prove that we can derive a string of the same form again if and only if the center~$y$ equals $ABC$ and then, this would correspond to applying $ABC\to\emptyword$ in~$G$ as intended.

As $m2,m3,m4$ require some nonterminal from $N'\setminus N$, $w\Rightarrow_{m1}w'$ is enforced. We can think of $w'$ being identical to $w$ but one occurrence of~$C$ that has been turned into~$\#_1$
and one occurrence of~$A$ that has been turned into~$\#_2$.
Also notice that $m1$ checks for the absence of $\#_2$, so it cannot be immediately reapplied.
Neither can we apply matrix $m3$ or $m4$, as this requires the presence of $\$$ or the presence of two occurrences of~$\#_2$, respectively.
Hence, we must continue with $w'\Rightarrow_{m2}w''$. Compared to~$w$, this string~$w''$ can be seen as being obtained by turning one occurrence of~$C$ and one occurrence of~$A$ into $\#_2$ and further one occurrence of $B$ into~$\$\$$. Moreover, as the forbidden context $BB$ is checked before applying the first rule $B\to\$\$$, we also know that $y=ABBC$ is ruled out. The forbidden context $\$C$ associated to the second rule of $m2$ ensures that in $w'$, no $B$ left to some~$C$ was turned into~$\$\$$ to get
$w''$. Finally, notice that, assuming that $w=w_1Bw_2$ is highlighting the occurrence of~$B$ that has been replaced by $\$\$$ after applying $m1$ and $m2$, and further assuming that $w''=w_1''\$\$w_2''$ is the according decomposition of~$w''$, then
\textcolor{black}{due to the absence of $BB$,}  
 $w_1''$ ends with $\#_2$ (as intended) or with $A$ or with $C$ and $w_2''$ starts with $\#_2$ (as intended) or with $A$ because of the forbidden context checks of $m2$.

As we cannot apply neither $m1$ nor $m2$ nor $m4$ on $w''$ by the presence of~$\#_2$ and $\$$ and the absence of~$\#_1$, we have to apply $m3$, i.e., $w''\Rightarrow_{m3}w'''$ is enforced.  Compared to~$w$, this string~$w'''$ can be seen as being obtained by turning one occurrence of~$C$ and one occurrence of~$A$ into $\#_2$ and one occurrence of $B$ into~$\emptyword$. Continuing our previous analysis, $w'''=w_1''w_2''$ such that $w_1''$ ends with $\#_2$ (as intended) or with $C$ and $w_2''$ starts with $\#_2$ (as intended).

On $w'''$, $m1$ is not applicable by the presence of $\#_2$, $m2$ is not applicable by the absence of $\#_1$, and $m3$ is not applicable by the absence of $\$$. 
So, we have to continue with $m4$, i.e.,
$w'''\Rightarrow_{m4}w^{iv}$.
Before deleting $\#_2$, we check for the forbidden context $C\#_2$. This guarantees that finally, only a string $w'''=w_1''w_2''$ such that $w_1''$ ends with $\#_2$ (as intended) and $w_2''$ starts with $\#_2$ (as intended) could survive. As one occurrence of~$\#_2$ was originally some~$A$ and one occurrence was originally some~$C$, by the structure of~$w$, we now know that $w=w_1Bw_2$ such that $w_1$ ends with an~$A$ (which was turned into $\#_2$ in the analyzed derivation) and $w_2$ starts with a~$C$ (which was initially turned into $\#_1$ and later turned into $\#_2$ in the analyzed derivation), i.e., $w_1=v_1A$ and $w_2=Cv_2$ such that $w''=v_1\#_2\$\$\#_2v_2$ as intended. In particular, this checks that indeed $y=ABC$ (and $x=v_1$ and $zt=v_2$).
Hence, necessarily $w^{iv}=xzt$ as intended.

 This argument finishes the induction step of our proof of the inclusion $L(G')\subseteq L(G)$, as finally $\alpha=\beta=\emptyword$.
\end{proof}

We must admit that the general procedure underlying Theorem~\ref{thm-gfm-matrix-interpretation} is quite naive, it is sometimes possible to further condense the matrices so that more checks can go in matrices of less length.
We are making this idea clear with Theorem~6 in \cite{FerKupRam2024}.
There, the authors considered the following two matrices of generalized forbidding matrix grammars:
$$\begin{array}{rcl}
m1&=&[(B\to \emptyword),(A\to\$),(C\to\#), \{S,AC,\#\}] \\
m2&=&[(\$\to \lambda),(\# \to \lambda), \{\$A,\$B,\$C\}]\\
\end{array}$$
They are simulating the deletion rule $ABC\to\emptyword$.
Instead of getting matrices of length five, we can do it more efficiently as {\color{black} you will see} in Theorem~\ref{thm-27623} next.

\begin{theorem}\label{thm-27623}
$\mathrm{RE}=\mathrm{MF}(2;7,6,2,3)$. 
\end{theorem}

\textcolor{black}{In the conference version, we had $\$$ as the forbidden context in the second rule of matrix $m1$. This caused a problem of re-applying $m1$ after applying $m2$. Now we have an easy where the forbidden context $\$$ is replaced with $\#$. This change now blocks re-applying $m1$ again until $m3$ is applied. }

\begin{proof}
 We assume that $\startsymbol$ is the start symbol of the type-0 grammar $G$ in $(4+1,1)$-GNF that we are going to simulate. \textcolor{black}{We now describe the simulating MF grammar~$G'$. As usual, the context-free rules of~$G$ are simulated by unconditional matrices of length~1.} The simulation of $ABC\to\emptyword$ is given below.
\begin{eqnarray*}
m1 & = & [(B \to \emptyword, AC),(A \to \$, \textcolor{black}{\#}), (C \to \#, \startaux)] \\
m2 & = & [(\# \to \#\#, \$A),(\# \to \#\#, \$B), (\$ \to \emptyword, \$C)]\\
m3 & = & [(\# \to \emptyword),(\# \to \emptyword),(\# \to \emptyword)]
\end{eqnarray*}

\textcolor{black}{The intended derivation would be, starting with a sentential form $w=\alpha ABC \beta t$, with $\alpha\in\{A,AB\}^*$, $\beta\in\{C,BC\}^*$, $t\in T^*$: \begin{eqnarray*}
    w &=& \alpha ABC \beta t\leadsto_{m1.1} \alpha AC \beta t\leadsto_{m1.2} \alpha \$C \beta t \leadsto_{m1.3} \alpha \$\# \beta t\\&\leadsto_{m2.1}& \alpha \$\#\# \beta t\leadsto_{m2.2} \alpha \$\#\#\# \beta t\leadsto_{m2.3} \alpha \#\#\# \beta t\\&\leadsto_{m3.1}& \alpha \#\# \beta t\leadsto_{m3.2}\alpha \#\beta t\leadsto_{m3.3}\alpha \beta t
\end{eqnarray*}}Note that $m3$ is an unconditional matrix \textcolor{black}{(and not counted in the corresponding measure)}. After $m1$ is applied, $m3$ cannot be applied as there will be only one $\#$ present in the string after $m1$. As $m1$ also cannot be reapplied \textcolor{black}{as $\#$ is present in the string}, $m2$ is the only possible application. After $m2$ is applied, the string will have three $\#$ and no $\$$, so $m2$ cannot be reapplied as the presence of $\$$ is required in the string\textcolor{black}{, while $m1$ cannot be applied as $\#$ is still present}. \textcolor{black}{Hence, on any sentential form that does not contain~$\startaux$ (as checked in the last rule of $m1$), the matrices $m1$, $m2$ and $m3$ have to be applied in order. Also, the presence of~$C$ is tested in $m1$, so that a sentential form on which $m1$ is applied is (by induction) of the form $w=\alpha \zeta \beta t$, with $\alpha\in\{A,AB\}^*$, $\beta\in\{C,BC\}^*$, $t\in T^*$, and $\zeta\in\{AC,ABC,ABBC\}$ being the center, with corner cases like $w=\alpha t$ and $w=\beta t$ (with $\alpha,\beta\neq\emptyword$). As the presence of $A,B,C$ is checked in $m1$, the corner cases are ruled out. Likewise, the center $\zeta=AC$ is ruled out by the check in $m1.1$. Now, assume $w\Ra_{m1}w'\Ra_{m2}w''$. This means that some $B$-occurrence was deleted, some $A$-occurrence was turned into $\$$, and some $C$-occurrence was turned into $\#$. However, in~$w$, any $A$ (that only occurs in $\alpha\zeta$) is followed by either a~$B$ or a~$C$; after deleting some~$B$, also an~$A$ can be the next symbol of an~$A$. However, all these possibilities are in forbidden context checks of $m2$. The only way how to survive these tests (and to derive~$w''$) is that we have touched the center, as there, $AC$ is possible, and rule $m1.3$ could turn this $C$-occurrence into $\#$. Moreover, the test of $m1.1$ tells us that we had to delete a $B$-occurrence in the center by applying $m1.1$ on $w=\alpha ABC\beta t$, so that $w\leadsto_{m1.1}\alpha AC\beta t$; this also rules out $\zeta=ABBC$. As explained, in order to survive the tests of $m2$, $w'=\alpha \$\#\beta t $ is enforced, and then $w''=\alpha \#\#\# \beta t $ follows deterministically, so that $w''\Ra_{m3}\alpha \beta t$ as intended.} 

\textcolor{black}{With these considerations, the correctness of the construction follows by induction on the derivation length.}
\end{proof}

As an alternative to the construction in Theorem \ref{thm-27623}, we could merge all rules in a single matrix and distribute the checks. Notice that we need not worry about reapplying this matrix, so that we can save some of these checks. This example also shows that even though the original idea about borrowing results from GFM failed, we still can profit from these obvious connections. This leads to Theorem~\ref{thm-25515}.

\begin{theorem}\label{thm-25515}
$\mathrm{RE}=\mathrm{MF}(2;5,5,1,\textcolor{black}5)$. 
\end{theorem}
\begin{proof}
Assume that 
$\startsymbol$ is the start symbol of the type-0 grammar $G$ in $(4+1,1)$-GNF that we are going to simulate. 
Note that $(\startaux \to \emptyword)$ 
is an unconditional rule and is interpreted as a single-rule unconditional matrix (as any other context-free rule of~$G$). 
We propose the following matrix $m$ to simulate $ABC\to\emptyword$:
\[
m = [(B \to \lambda, AC), (A \to \startsymbol,\startaux), (C \to \startaux, \startsymbol{}B), (\startaux \to \emptyword, \startsymbol{}C), (\startsymbol \to \emptyword, \startsymbol{}A)]\,.
\]
The intended simulation is 
as follows, using $\leadsto$ to denote a derivation step ``within'' applying~$m$, where $\alpha\in\{A,AB\}^*$, $\beta\in\{BC,C\}^*$ and $t\in T^*$:
\[\alpha ABC\beta t\leadsto \alpha AC\beta t\leadsto \alpha \startsymbol{}C\beta t\leadsto \alpha \startsymbol{}\startaux \beta t\leadsto \alpha \startsymbol \beta t \leadsto \alpha  \beta t\,. \]
By \textcolor{black}{a straightforward} induction \textcolor{black}{on the number of derivation steps of the grammar~$G$}, $L(G)\subseteq L(G')$ follows \textcolor{black}{from this explanation}.

Why are no unintended derivations possible with this MF grammar~$G'$?
For an inductive argument, {\color{black} consider a string~$w$ that is  derivable in~$G'$. We will now show that $w$ is also derivable in $G$ so that $L(G')\subseteq L(G)$}. 
First, observe that applying~$m$ is only possible on a string~$w$ that is derived in Phase~2 of~$G$ according to Proposition~\ref{prop:4+1,1-phase-2-charac} as we test for the presence of $C$ \textcolor{black}{(Rule 3 demands the presence of $C$)} and for the absence of~$\startaux$.
Also, because we actually test for the presence of $A,B,C$, we can assume that
$w=\alpha \beta t$ for $\alpha\in\{A,AB\}^+$, $\beta\in\{BC,C\}^+$ and $t\in T^*$. Hence, $w=\alpha'\zeta\beta't$, where $\alpha'$ is  a prefix of~$\alpha$, $\beta'$ is a suffix of $\beta$ and $\zeta\in \{ABC,ABBC,AC\}$ is the center. Upon applying~$m$, the forbidden context of the first rule excludes the possibility $\zeta=AC$. Consider $w\leadsto w'$. Then, $w'$ originates from $w$ by deleting an arbitrary occurrence of~$B$ within~$w$. By the structure of the encoding, this could be in $\alpha'$, $\zeta$, or $\beta'$. Next, with $w'\leadsto w''$, we substitute any occurrence of~$A$ in~$w'$ with~$\startsymbol$. This can happen only in $\alpha'$ or in~$\zeta$. If it would have happened in $\alpha'$, then to the right of it, we would see either an~$A$ or a~$B$, and this would be still true for $w'''$ obtained from $w''$ by replacing any $C$ by~$\startaux$. Therefore, the forbidden contexts of the third and \textcolor{black}{last} rules of~$m$ catch this situation, i.e., $w''=\alpha' \zeta'\beta' t$ is enforced. Moreover, the same argument rules out the case $\zeta'=\startsymbol BC$, i.e., $w''=\alpha' \startsymbol C\beta' t$. By looking at the forbidden context of the penultimate rule of~$m$, we understand that only $w'''=\alpha'\startsymbol\startaux\beta't$ is possible, and deleting $\startsymbol$ and $\startaux$ using the last two rules of~$m$ necessarily converts $w'''$ into $w^4=\alpha'\beta't$ and we can finally observe that $w^4$ can be obtained (within~$G$) by applying $ABC\to\emptyword$ to~$w$. This enables us to prove $L(G')\subseteq L(G)$ by induction \textcolor{black}{on the number of derivation steps of~$G'$}.
\end{proof}

\textcolor{black}{The previous theorem improves on a result of the conference paper, where we only obtained a matrix length of six. The idea of postponing the $\startsymbol A$ check was an easy fix.}

\LV{\subsection{Computational Completeness using $(3+1,1)$-GNF}}
In the following, we will obtain some computational completeness results using type-0 grammars in $(3+1,1)$-GNF.

\textcolor{black}{\begin{remark}\label{rem-24818}
In the conference version, we have claimed  
$\mathrm{RE}=\mathrm{MF}(2;4,8,1,8)$.
Unfortunately, we found a malicious derivation in one of the cases.
More precisely, we had proposed the following matrix for simulating $ABBBA\to\emptyword$:\begin{align*}
    m={}& [(B\to \startsymbol,\startaux),(B\to \startsymbol,\startsymbol A),(B\to \startaux,A\startsymbol),(A\to\emptyword, \startsymbol B), 
       \\
    & \ (A\to\emptyword,B\startaux),(\startsymbol\to\emptyword,B\startsymbol),(\startaux\to\emptyword,A\startaux),(\startsymbol\to\emptyword,\startsymbol{}A)]\,.
\end{align*}
Now, consider the following derivation:
$BBABA\leadsto_1 S'BABA\leadsto_2 S'S'ABA\leadsto_3 S'S'ASA\leadsto_4S'S'AS\leadsto_5S'S'S\leadsto_6S'S\leadsto_7S'\leadsto_8\emptyword$.
To fix this, we had to introduce two more rules in this matrix that only test if the symbol to the right of the introduced~$S$ was different from~$A$ and from~$B$. 
\end{remark}}

\begin{theorem}\label{thm-2410110}
$\mathrm{RE}=\mathrm{MF}(2;4,\textcolor{black}{10},1,\textcolor{black}{10})$.
\end{theorem}
\begin{proof}
We start with a type-0 grammar $G=(N,T,P,\startsymbol)$ in $(3+1,1)$-GNF.
The rule $ABBBA\to\emptyword$ is supposed to be simulated by the following matrix $m$:    

\begin{align*}
    m={}& [(B\to \startsymbol,\startaux),(B\to \startsymbol,\startsymbol A),(B\to \startaux,A\startsymbol),
 \textcolor{black}{(\startaux\to\startaux,\startaux A),
   (\startaux\to\startaux,\startaux B),}
    \\
    & \ (A\to\emptyword, \startsymbol B), (A\to\emptyword,B\startaux),(\startsymbol\to\emptyword,B\startsymbol),(\startaux\to\emptyword,A\startaux),(\startsymbol\to\emptyword,\startsymbol{}A)]\,.
\end{align*}
The intended simulation \textcolor{black}{of $ABBBA\to\emptyword$ by $m$} is as follows. \textcolor{black}{Multiple numbers as subscripts of $\leadsto$ mean that only one rule changed the sentential form and the others provided mere checks.} 
\textcolor{black}{Let $\alpha\in\{AB,ABB\}^*$, $\beta\in\{BA,BBA\}^*$ and $t\in T^*$.}
\textcolor{black}{\begin{align*}
    \alpha ABBBA\beta t &\leadsto_1 \alpha AB\startsymbol BA\beta t\leadsto_2 \alpha AB\startsymbol\startsymbol A\beta t \leadsto_{3,4,5} \alpha A\startaux\startsymbol\startsymbol A\beta t\\ 
    &\leadsto_6\alpha A\startaux\startsymbol\startsymbol \beta t \leadsto_7\alpha \startaux\startsymbol\startsymbol\beta t 
    \leadsto_8\alpha \startaux\startsymbol\beta t \leadsto_9 
     \alpha \startsymbol\beta t\leadsto_{10}\alpha \beta t
\end{align*}}\textcolor{black}{For the simulation of the context-free rules of~$G$, we use unconditional single-rule matrices of~$G'$; this completely describes the MF grammar~$G'$. By a simple induction argument on the number of derivation steps of~$G$, $L(G)\subseteq L(G')$ follows.}

\textcolor{black}{For the converse implication, we first state a simple observation that we will also call \emph{Rule-1 Observation}: If $w_1$ is obtained from $w$ by applying Rule~1 of~$m$ to replace an occurrence of~$B$ within a substring of the form $ABA$ or $ABBA$, then matrix~$m$ cannot be applied completely to~$w$.\\\emph{Proof:} If we replace $B$ by $S'$ within a subword $ABA$, then clearly the subword $S'A$ is created and Rule~2 becomes inapplicable. A similar reasoning enforces us to replace the first occurrence of $B$ within a subword $ABBA$ by $S'$, so that $w_1$ contains the subword $AS'BA$. Whatever $B$ we replace on producing $w_2$, where $w_1\leadsto_2w_2$, the subword $AS'$ will remain, blocking Rule~3. Hence, in every case, the application of $m$ cannot be completed.\hfill$\Diamond$}
\\[1ex]
In order to analyze sentential forms that should not terminate, we first consider the case when the matrix $m$ is applied to a sentential form that contains the symbol~$\startsymbol$ (the absence of the symbol $\startaux$ is checked by the first rule, but not $\startsymbol$). In this case, the sentential form is  $w=\alpha \startsymbol t$ for some $\alpha\in\{AB,ABB\}^*,\ t\in T^* $. 
\\[1ex]
\noindent\textcolor{black}{\underline{Claim~1:} Let  $w=\alpha \startsymbol t$ for some $\alpha\in\{AB,ABB\}^+,\ t\in T^* $. Then, matrix $m$ cannot be applied completely to~$w$.\\
\emph{Proof of Claim~1:}
Consider $w\leadsto_1 w_1$. This means that $w_1=\alpha'S'\alpha''S't$. In order to survive the context check of the second rule, $\alpha''$ is either empty or starts with~$B$, as it cannot start with~$A$. If it starts with~$B$, then $\alpha'$ must end with~$A$. This will prevent the third rule from being applicable. Thus, $\alpha''=\emptyword$; then $\alpha'$ should not end with $A$ in order to make Rule~3 applicable. Hence, it ends with~$AB$. Thus, $w_1=\widehat\alpha ABS'S't\leadsto_2 w_2$. By Rule~2, some $B$ within $\widehat\alpha ABS'$ has to be replaced that does not see $A$ to its left.  However, the checks of Rules~6 and~8 (forbidding $S'B$ and $BS'$) force us to replace a $B$ by $S'$  within $\widehat\alpha$  that does not see $A$ to its left (yieding $\Tilde{\alpha}$ from $\widehat\alpha$) and then the $B$ next to $S'S't$ by $S$ to avoid the suffix $BS'S't$. With $w_2\leadsto_3 w_3$, we now have $w_3=\Tilde{\alpha}ASS'S't$. However, as the $S'$ within $\Tilde{\alpha}$ must see $B$ to its left, and this is still the case after applying Rules~4 through~7, Rule~8 will not be applicable and the derivation is stuck.\hfill$\Diamond$}
\\[1ex]
\textcolor{black}{By similar arguments, we can discuss the following corner case.\\[1ex]\underline{Claim~2:} Let  $w=\alpha  t$ for some $\alpha\in\{AB,ABB\}^+,\ t\in T^* $. Then, matrix $m$ cannot be applied completely to~$w$.}

\noindent\textcolor{black}{\emph{Proof of Claim~2:} Let $\alpha=\alpha'\alpha''$, with $\alpha''\in \{AB,ABB\}$. Assume $w=\alpha t\leadsto_1 w_1\leadsto\cdots$ is starting some complete application of~$m$. By the Rule-1 Observation, $w_1=\alpha'\alpha_1''t$: in order to avoid blocking, we cannot replace any~$B$ occurring in $\alpha'$ as this would necessarily be within a substring $ABA$ or $ABBA$. Also, $\alpha'\neq\emptyword$ as a complete application of $m$ would finally delete 5 letters. In order to pass the forbidden context test $AS'$ of Rule~3, we cannot touch the first~$B$ of $\alpha''$ with Rule~1, which excludes $\alpha''=AB$, i.e., we now know that $\alpha''=ABB$, and enforces $\alpha_1''=ABS'$. Similarly, also the second rule must be applied in a manner such that the forbidden context test $AS'$ of Rule~3 is passed. Hence, $\alpha'$ must contain a substring $ABB$ and we will replace the second of these $B$'s. Therefore, $\alpha'=\overline\alpha ABB\overline{\overline\alpha}$, and with $w_1\leadsto_2 w_2$, $w_2=\overline\alpha ABS'\overline{\overline\alpha}ABS'$. But now observe the Rule~8: it has $BS'$ as a forbidden context, and no rule but the third rule touches $B$ or $S'$. Yet, it is impossible to get rid of both occurrences of the substring $BS'$ in $w_2$ by applying Rule~3 once. Therefore, the derivation of~$m$ is stuck (as desired).\hfill$\Diamond$}
\\[1ex]
\textcolor{black}{As the test are done sequentially and their order can be important, the second type of corner case needs a separate analysis.\\[1ex]
\underline{Claim~3:} Let  $w=\beta  t$ for some $\beta\in\{BA,BBA\}^+,\ t\in T^* $. Then, matrix $m$ cannot be applied completely to~$w$.\\
\emph{Proof of Claim~3:} Let $\beta=\beta'\beta''$, with $\beta'\in \{BA,BBA\}$. Assume $w=\beta t\leadsto_1 w_1\leadsto\cdots$ is starting some complete application of~$m$. By the Rule-1 Observation, $w_1=\beta_1'\beta''t$. Also, $\beta''\neq\emptyword$ as a complete application of $m$ would finally delete 5 letters. Therefore, $\beta_1'=S'BA$ as otherwise, we create the substring $S'A$ which would block Rule~2. The forbidden context $S'B$ of Rule~6 tells us that we have to replace the \textcolor{black}{remaining} $B$-occurrence in $\beta_1'$.
\\[1ex]
\underline{Case 1:} $w_1\leadsto_2 w_2=\beta_2'\beta''t$ with $\beta_2'=S'S'A$.
Now, if $w_2\leadsto_3w_3$, then $w_3=\beta_2'\beta_3''t$, where $\beta_3''$ is obtained from $\beta''$ by replacing one occurrence of~$B$ by~$S$. But then, the symbol to the right of~$S$ must be either~$A$ or~$B$. This blocks the derivation by the forbidden contexts of Rules~4 and~5.
\\[1ex]
\underline{Case 2:} $w_1\leadsto_2 w_2=\beta_1'\beta_2''t\leadsto_3 w_3=\beta_3'\beta_2''t$ with  $\beta_3'=S'SA$ and $\beta_2''=\overline{\beta}BS'A\overline{\overline{\beta}}$; notice that the forbidden context $AS'$ of Rule~3 prevents choosing $\beta_2''=\overline{\beta}S'A\overline{\overline{\beta}}$ or $\beta_2''=\overline{\beta}S'BA\overline{\overline{\beta}}$, because $\beta_1'\overline{\beta}$ ends with~$A$. However, the forbidden context $BS'$ of Rule~8 will now block this derivation.\hfill$\Diamond$}
\\[1ex]
Consider now the case when there is no $\startsymbol,\startaux$ in the sentential form, but there is no substring $BBB$ either, thus, \textcolor{black}{in view of having treated the two corner cases, we have to prove:\\[1ex]
\underline{Claim~4:} Consider a sentential  form $w=\alpha ABBA\beta t$ with $\alpha\in\{AB,ABB\}^*$, $\beta\in\{BA,BBA\}^*$, $t\in T^*$. Then, matrix $m$ cannot be applied completely to~$w$.\\
\emph{Proof of Claim~4:} By the structure of~$w$, all $B$'s occur either in a subword $ABA$ or in a subword $ABBA$; the claim follows with the Rule-1 Observation.
\hfill$\Diamond$}
\\[1ex]
\noindent
\textcolor{black}{\underline{Claim~5:} Let us assume $w\leadsto w_1\leadsto w_2\leadsto w_3$ for some string $w$ that can be derived in $G$ and $G'$ such that Rule~1 replaces one occurrence of $B$ in the subword $ABBB$ of~$w$, i.e., $w=w'ABBBw''$. Then, in order to apply~$m$ completely, $w_3=w'ASS'S'w''$ and $w''$ must start with $A$\textcolor{black}{, so that $w$ contains the center $ABBBA$}.\\
\emph{Proof of Claim~5:} If the first occurrence of $B$ in the subword $ABBB$ of~$w$ would be replaced by Rule~1, then we create a subword $AS'$ that will block Rule~3.
Hence, Rule~1 will replace the second or third
occurrence. 
In both cases, we see a subword $BS'$ that is a forbidden context of Rule~8. \\
\underline{Case 1:} $w_1=w'ABS'Bw''$. Then, Rule~2 cannot replace the first occurrence of~$B$ in the substring $ABS'B$, as this would create the subword $AS'$ in $w_2$ (with $w_1\leadsto_2w_2$ and hence block Rule~3. As we have to avoid both the substrings $BS'$ and $S'B$ as forbidden contexts of Rules~8 and~6, respectively, both occurrences of $B$'s in the substring $ABS'B$ must be replaced. Hence, $w_2=w'ABS'S'w''\leadsto_3 w_3=w'ASS'S'w''$ is enforced. In order to apply Rule~6, $w''$ must start with $A$. \\
\underline{Case 2:} $w_1=w'ABBS'w''$. Then, 
 $w''$ must start with $B$ so that we can apply Rule~2 at all. \textcolor{black}{This means that $w$ contains the center $ABBBBA$.} Again, we have to replace the two $B$'s that are next to $S'$ in order to avoid the substrings $S'B$ and $BS'$. With the same reasoning as in Case~1, this means that actually in order to avoid these two substrings, $w_3=w'ABSS'S'w'''$ is enforced \textcolor{black}{(as $w_3=w'ABS'S'Sw'''$ is impossible by Rule 4, since $w'''$ starts with $A$)}  and $w''=Bw'''$ starts with $BA$. However, this creates the substring $BS$ and hence blocks Rule~7. \hfill$\Diamond$}

\textcolor{black}{Let us consider some string $w$ that can be derived in $G$ and $G'$. Assume that $w\Rightarrow_{G'}w'$. If this derivation step was caused by applying a singleton matrix, this corresponds to a single derivation step in $G$ as well, so that $w\Rightarrow_Gw'$ follows. More interestingly, consider $w\Rightarrow_mw'$, i.e., \[w\leadsto_1 w_1\leadsto_2 w_2\leadsto_{3,4,5} w_{3,4,5}\leadsto_6 w_6\leadsto_7 w_7\leadsto_8 w_8\leadsto_9 w_9\leadsto w_{10}=w'\,.\]
By Claim~1, this means that $S'$ does not occur in~$w$. By the forbidden context of Rule~3, our assumption implies $w\in\{AB,ABB\}^*\{BA,BBA\}^*T^*$ according to Equation~\eqref{eq:(3+1,1)-GNF}. Claims~2 and~3 mean that, as $w\Rightarrow_mw'$, we see that $w\in\{AB,ABB\}^+\{BA,BBA\}^+T^*$. Hence, $w=\alpha\zeta\beta t$ with $\alpha\in \{AB,ABB\}^*$, $\zeta\in\{ABBA,ABBBA,ABBBBA\}$, $\beta\in \{BA,BBA\}^* $ and $t\in T^*$. Claim~4 rules out the center $\zeta=ABBA$. Claim~5, together with the Rule-1 Observation, rules out the center $\zeta=ABBBBA$. Hence, only a string~$w$ with center $\zeta=ABBBA$ could yield some $w'$ upon applying $m$ (as intended). Moreover, Claim~5 argues that $w_1=\alpha ABS'BA\beta t$, $w_2=\alpha ABS'S'A\beta t$, $w_{3,4,5}=\alpha ASS'S'A\beta t$.
Now, observe that in Rules~9 and~10, the substrings $AS$ and $S'A$ are forbidden, but both are present in $w_3$. As $S$ is deleted after checking the context $AS$ and the last occurrence of $S'$ is deleted after checking the context $S'A$, we conclude that the only way to avoid blocking by these substrings is to delete both explicitly noted occurrences of~$A$ when applying Rules~6 and~7. Moreover, as $\alpha$ will end with $B$ if it is non-empty, we should first delete the rightmost of both occurrences. This means that $w_6=\alpha ASS'S'\beta t$ and $w_7=\alpha SS'S'\beta t$. The remaining steps are very deterministic, and hence $w'=w_{10}=\alpha\beta t$ follows. This clearly corresponds to one application of the rule $ABBBA\to\emptyword$. Now, the inclusion $L(G')\subseteq L(G)$ follows by an easy induction on the number of derivation steps of~$G'$.
}
\end{proof}

We can exploit a larger degree in particular when using $(3+1,1)$-GNF.
Our aim is to decrease the number of nonterminals.

\begin{theorem}
    \label{thm-45934}
    $\mathrm{RE}=\mathrm{MF}(4;5,9,3,4)$.
\end{theorem}

\begin{proof}
We start with a type-0 grammar\LV{ $G=(N,T,P,\startsymbol)$} in $(3+1,1)$-GNF with the \LV{nonterminal }alphabet $N=\{\startsymbol,\startaux,A,B\}$. The context-free rules of $G$ are translated into unconditional short matrices (of length $1$) in the simulating GFM grammar $G'$, with\LV{ nonterminals} $N'=N\cup \{\#\}$. The matrices of $G'$ for simulating \LV{the only non-context-free  shrinking rule} $ABBBA\to\emptyword$ are given below:   
\color{black}
\begin{eqnarray*}
m1 &=& [(B\to \#,\#),(B\to \#,\startsymbol),(B\to \#,\startaux),(A\to A,A\#A)]\\
m2 &=& [(\#\to \#,B\#),(\#\to \#,\#B), (\#\to  \emptyword,A\#\#A),(\#\to\#)]\\
m3 &=& [(\#\to \emptyword),(A\to \emptyword),(A\to \emptyword,\#A),(\#\to \emptyword,A\#)]
\end{eqnarray*}
\color{black}
For $\alpha\in \{AB,ABB\}^*$, $\beta\in\{BA,BBA\}^*$ and $t\in T^*$, the intended simulation is
\begin{equation}\label{eq:ABBBA-simulation-in-thm-451134}\alpha ABBBA \beta t \Rightarrow_{m1} \alpha A\#^3 A\beta t \Rightarrow_{m2} \alpha A\#^2A\beta t \Rightarrow_{m3} \alpha \beta t\, ,\end{equation}
 \textcolor{black}{with the last step being, more precisely, 
 \begin{equation}\label{eq:m3-in-thm-451134}
 \alpha A\#\#A\beta t \leadsto_{m3.1} \alpha A\#A\beta t \leadsto_{m3.2} \alpha A\#\beta t \leadsto_{m3.3} \alpha \#\beta t \leadsto_{m3.4} \alpha \beta t\, ,\end{equation}}proving $L(G) \subseteq L(G')$ \textcolor{black}{by a simple induction argument on the number of derivation steps of~$G$}. 

To prove the converse, let us first consider\LV{ the case when a sentential form contains $\startsymbol$ or $\startaux$. In this case, matrix $m1$ cannot be applied since the second and third rules of $m1$ forbids $\startsymbol$ and $\startaux$ respectively. Hence $m2, m3$ also cannot be applied due to the absence of $\#$. So, the derivation is stuck. Hence, we simulate all context-free rules of Phase 1 in $(3+1,1)-$GNF using its corresponding unconditional matrix in $G'$. After the simulation of $\startaux \to \emptyword$, {\color{black} we enter Phase 2 of $(3+1,1)-$GNF where any sentential form $w$ (derivable both by~$G$ and $G'$) can be decomposed as} \textcolor{black}{$w=\alpha\beta t$ where $\alpha\in\{AB,ABB\}^*$, $\beta\in\{BA,BBA\}^*$}, $t\in T^*$.} (In fact, for $G'$, this also follows by induction.)

\color{black}
Let us first start with some simple observations, concerning, in particular the number of occurrences of~$\#$ in a sentential form.:
\begin{enumerate}
    \item When looking at some sentential form~$w$ from $\{A,B\}^*T^*$, then only matrix $m1$ is applicable.
    \item Matrix $m1$ can be applied only to strings that do not contain any symbol from $\{\startsymbol,\startaux,\#\}$.
    \item After applying $m1$ to~$w\in \{A,B\}^*T^*$, i.e., $w\Rightarrow_{m1}w'$, $|w'|_\#=3$.
    \item Because of the last two rules of $m2$, any string to which $m2$ is successfully applied must contain at least two occurrences of~$\#$.
    \item Likewise, any string to which $m3$ is successfully applied must contain at least two occurrences of~$\#$.
    \item Hence, there is no matrix that is applicable to strings containing exactly one occurrence of~\#.
    \item Upon applying $m2$, the number of occurrences of~\# is decreased by one.
    \item Upon applying $m3$, the number of occurrences of~\# is decreased by two.
\end{enumerate}

\smallskip
\noindent
\underline{Claim 0:} In any terminating derivation, to a string from $\{A,B\}^+T^*$, we have to apply the matrices $m1$, $m2$ and $m3$ in this order, each matrix exactly once. Moreover, after doing this successfully, we return with a string from  $\{A,B\}^*T^*$.

\begin{proof}
Consider $w\in \{A,B\}^+T^*$. As $w\notin T^*$, we have to continue the derivation somehow.
By Observation~1, we have to apply matrix $m1$, i.e., $w\Rightarrow_{m1}w'$. $|w'|_\#=3$ by Observation~3. By Observation~2, only $m2$ or $m3$ are applicable on $w'$. If we would apply $m3$ successfully on $w'$, we arrive at a string with exactly one occurrence of~\# by Observation~8; then, the derivation is blocked by Observation~6. Therefore, we have to apply matrix $m2$ to $w'$, i.e., $w'\Ra_{m2}w''$. By Observation~7, $|w''|_\#=2$. Hence by Observation~2, we can again apply only matrices $m2$ or $m3$. If we would apply $m2$ successfully on $w''$, we arrive at a string with exactly one occurrence of~\# by Observation~7; then, the derivation is blocked by Observation~6. Hence, $w''\Ra_{m3}w'''$ is enforced as claimed. Moreover, by Observation~8, $|w'''|_\#=0$.\renewcommand{\qed}{\hfill$\Diamond$}
\end{proof}

In the following, we only consider terminating derivations, without making this always explicit. 
In particular, we will oftentimes refer to Claim~0 in this way.

\smallskip
\noindent
\underline{Claim 1:} If $\alpha\in \{AB,ABB\}^+$, $\beta\in\{BA,BBA\}^+$ and $t\in T^*$, then for $w=\alpha\beta t$, $w\Ra w'\leadsto_{m.1}w''\leadsto_{m.2}w'''$ is only possible if $\alpha=\alpha'\alpha''$ and $\beta=\beta''\beta'$ such that $\alpha'\in \{AB,ABB\}^*$, $\beta'\in\{BA,BBA\}^*$ and $\alpha''\beta''=ABBBA$.
Moreover, then we had applied matrix~$m1$ and $w'=w''=w'''=\alpha'A\#\#\#A\beta't$, with $m=m2$.

\begin{proof}
Consider $w=\alpha\beta t$ and $w\Ra w'\leadsto_{m.1}w''\leadsto_{m.2}w'''$ with $\alpha\in \{AB,ABB\}^+$, $\beta\in\{BA,BBA\}^+$ and $t\in T^*$. By Claim~0, we know that $w\Ra w'$ was due to applying matrix $m1$ and $m=m2$. By the forbidden context of $m1.4$, we know that $w'$ was obtained from $w$ by replacing exactly three occurrences of~$B$ by $\#$ such that no such  replacement happened in a substring $ABA$.
\begin{itemize}
    \item If at least one $B$ was replaced within a substring $BBB$, then all occurrences have to be replaced in order to survive the tests of $m2.1$ and $m2.2$. For a similar reason, this would only help if there was no substring $BBBB$ of $w$ touched this way. Hence, possibly, $w'=w''=w'''=\alpha'A\#\#\#A\beta't$ as claimed.
    \item If one $B$  was replaced within a substring $BB$ (that is not a substring of $BBB$), then both occurrences have to be replaced. If not, again this is caught by either $m2.1$ or $m2.2$. However, if two such occurrences are replaced, still $m1$ replaces one more occurrence. Where could this occurrence of $B$ be within $w$? As we survived the test of $m1.4$, it cannot be in a substring $ABA$. (Observe that as $\alpha\neq\emptyword$ and $\beta\neq\emptyword$, any $B$-occurrence has a left neighbor letter and a right neighbor letter, so that this test of $m1.4$ covers all $B$-occurrences that do not occur in a substring $BB$.) But as discussed before, it cannot be of any larger substrings of $B$'s either. 
\end{itemize}
This discussion shows that indeed the situation as described is enforced.\renewcommand{\qed}{\hfill$\Diamond$}
\end{proof}

\smallskip
\noindent
\underline{Claim 2:}  If $\alpha\in \{AB,ABB\}^+$ and $t\in T^*$, then for $w=\alpha t$, $w\Ra w'\leadsto_{m.1}w''\leadsto_{m.2}w'''$ is only possible if $\alpha = \alpha_1ABB\alpha_2AB$, with $\alpha_1,\alpha_2\in\{AB,ABB\}^*$.
Moreover, then we had applied matrix~$m1$ first and then $m=m2$, and $w'=w''=w'''= \alpha_1A\#\#\alpha_2A\#  t$.

\begin{proof}
By revisiting the proof of the previous claim, one understands that the $B$-occurrence which is the suffix~$B$ has to be replaced in order to survive the tests of $m1.4$, $m2.1$ and $m2.2$. For the same reason, two $B$'s of a substring $ABB$ have to be replaced in order to survive the test of $m1.4$. (This type of survival also rules out the strings~$\alpha$ with suffix $ABB$.) Hence, the claimed structure of strings is enforced. \renewcommand{\qed}{\hfill$\Diamond$}
\end{proof}

\noindent
Very similarly, one can also show the following claim.

\smallskip
\noindent
\underline{Claim 3:}  If $\beta\in\{BA,BBA\}^+$  and $t\in T^*$, then for $w=\beta t$, $w\Ra w'\leadsto_{m.1}w''\leadsto_{m.2}w'''$ is only possible if $\beta=BA\beta_1BBA\beta_2$, with  $\beta_1,\beta_2\in\{BA,BBA\}^*$.
Moreover, then we had applied matrix~$m1$ first and then $m=m2$, and $w'=w''=w'''=\#A\beta_1\#\#A \beta_2t$.

\smallskip
\noindent
Let us now continue to look at possible derivations.

\smallskip
\noindent
\underline{Claim 4:}  If $\alpha\in \{AB,ABB\}^*$, $\beta\in\{BA,BBA\}^*$ and $t\in T^*$,  then for $w=\alpha\beta t$, $w\Ra w'\Ra w''$ is only possible if first we applied matrix $m1$ and then we applied matrix $m2$. Moreover, $\alpha=\alpha'\alpha''$ and $\beta=\beta''\beta'$ such that $\alpha'\in \{AB,ABB\}^*$, $\beta'\in\{BA,BBA\}^*$ and $\alpha''\beta''=ABBBA$. Then, $w'=\alpha'A\#\#\#A\beta't$ and $w''=\alpha'A\#\#A\beta't$.

\begin{proof}
By Claim~0, we know that we first have to apply $m1$, then $m2$. Having the possibility to do this also rules out the special case of $\alpha=\beta=\emptyword$: we have derived a terminal word in that case anyways.
Hence, three cases remain:
\begin{itemize}
    \item If $\alpha\neq\emptyword$ and $\beta=\emptyword$, then from Claim~2, we know that we should discuss a word $w'=\alpha_1A\#\#\alpha_2A\#  t$ for some $\alpha_1,\alpha_2\in\{AB,ABB\}^*$. We understand that $w'\leadsto_{m2.1}w'\leadsto_{m2.2}w'$. However, then $w'$ contains the substring $A\#\#A$ and hence $m2.3$ cannot be applied as it should. Hence, the derivation is blocked.
    \item If $\alpha=\emptyword$ and $\beta\neq\emptyword$, then a similar reasoning applies, now using Claim~3.
    \item If $\alpha\neq\emptyword$ and $\beta\neq\emptyword$, then from Claim~1, we learn to consider a word $w'=\alpha'A\#\#\#A\beta't$. Now, $w'\leadsto_{m2.1}w'\leadsto_{m2.2}w'\leadsto_{m2.3}\alpha'A\#\#A\beta't\leadsto_{m2.4}\alpha'A\#\#A\beta't=w''$ is enforced as claimed.
\end{itemize}
This completes the case discussion for this claim.\renewcommand{\qed}{\hfill$\Diamond$}
\end{proof}

The next claim is indeed again a consequence of the arguments leading to Claim~0, basically observing again what matrix $m3$ does, also see Eq.~\eqref{eq:m3-in-thm-451134}.

\smallskip
\noindent
\underline{Claim 5:}  If $\alpha\in \{AB,ABB\}^*$, $\beta\in\{BA,BBA\}^*$ and $t\in T^*$,  then for $w=\alpha A\#\#A\beta t$, $w\Ra w'$ is only possible
if we apply matrix $m3$. Then, necessarily, $w'=\alpha\beta t$.

\begin{proof}
As mentioned, we have to necessarily apply matrix $m3$. Hence, $w=\alpha A\#\#A\beta t\leadsto_{m3.1}\alpha A\#A\beta t$. The next two rules delete two occurrences of~$A$. But they cannot be selected arbitrarily, as $m3.3$ and $m3.4$ check the forbidden contexts $\#A$ and $A\#$, respectively. Both contexts are present in $\alpha A\#A\beta t$. The only way to survive these tests is to delete both of the explicitly mentioned $A$-occurrences, in a particular order: first delete the second $A$ and then the first $A$. More specifically, $\alpha A\#A\beta t\leadsto_{m3.2} \alpha A\#\beta t\leadsto_{m3.3} \alpha \#\beta t\leadsto_{m3.4}\alpha\beta t$ is enforced, as required.\renewcommand{\qed}{\hfill$\Diamond$}
\end{proof}

Let us return to consider $w$ that can be derived both by~$G$ and $G'$ can be decomposed as $w=\alpha\beta t$ where $\alpha\in\{AB,ABB\}^*$, $\beta\in\{BA,BBA\}^*$, $t\in T^*$.
Assume that $w\Ra^+\Tilde{w}$ (in $G'$) such that in this derivation sequence $w=w_0\Ra w_1\Ra \cdots \Ra w_n=\Tilde{w}$, $w_i\in \{AB,ABB\}^*\{BA,BBA\}^*T^*$ implies $i=0$ or $i=n$, then our considerations show that $n=3$ as, by Claim~4, necessarily $w_0\Ra_{m1}w_1=\alpha'A\#\#\#A\beta't\Ra_{m2}w_2=\alpha'A\#\#A\beta't$, for appropriately chosen prefix $\alpha'$ of $\alpha$ and suffix $\beta'$ of $\beta$, such that $\alpha'ABBBA\beta'=\alpha\beta$. Then by Claim~5, $w_2\Ra_{m3}w_3=\alpha'\beta' t$.
Finally, observe that $w\Ra_G w_3$ by one application of $ABBBA\to\emptyword$. Again by straightforward induction on the number of derivation steps of~$G'$, $L(G')\subseteq L(G)$ follows.
\end{proof}

\color{black}
Notice that the inductive proof was largely simplified by first arguing about the number of occurrences of~\# in a sentential from derivable in the simulating grammar. This helped reduce the number of cases to be considered in the remaining argument.

The reader might wonder if one could avoid a degree as large as four, in particular, as this is only used once. But the proof of Claim 2 shows that indeed this check is necessary and cannot be replaced, say, by $\#A\#$, since  for a string $ABBABBABABt$, we can get  $ABBA\#\#ABA\#t$ by applying  $m1$ and neither $A\#A$ nor $\#A\#$ checks suffice for this. This can lead to $ABBBAt$ when $m3$ is applied and finally to $\lambda$. 
However, at the expense of one additional context check, we can decrease the degree to three, as we see next.

\begin{theorem}\label{thm-351034}
    $\mathrm{RE}=\mathrm{MF}(3;5,10,3,4)$.
\end{theorem}

\begin{proof} As the proof very much parallels that of the previous theorem, we basically only refer to differences in the simulations.
For instance, the erasing rule $ABBBA\to\emptyword$ is simulated by the following matrices. 
\begin{eqnarray*}
m1 &=& [(B\to \#,\#),(B\to \#,\startsymbol),(B\to \#,\startaux),(A\to A,A\#A)]\\
m2 &=& [(\#\to \#,B\#),(\#\to \startaux,\#B), (\#\to\#,AS), (S\to  \emptyword,SA)]\\
m3 &=& [(\#\to \emptyword),(A\to \emptyword),(A\to \emptyword,\#A),(\#\to \emptyword,A\#)]
\end{eqnarray*}

Notice that only the matrix $m2$ has changed. In particular, the intended simulation of Eq.~\eqref{eq:ABBBA-simulation-in-thm-451134} stays the same. The intended application of $m2$ is now:
\begin{eqnarray*} \alpha A\#^3 A\beta t &\leadsto_{m2.1}& \alpha A\#^3 A\beta t \leadsto_{m2.2} \alpha A\#\startaux\# A\beta t \leadsto_{m2.3} \alpha A\#\startaux\# A\beta t \\&\leadsto_{m2.4}& \alpha A\#^2A\beta t\,.\end{eqnarray*}

For the converse direction, all considerations leading to the list of observations also stay the same, as they only bother about the number of occurrences of~\#. Hence, also Claim~0 is also valid.
As the context checks in rules $m2.1$ and $m2.2$ stay the same, we have to slightly re-word other claims as follows; the proofs are still basically the same.

\smallskip
\noindent
\underline{Claim 1:} If $\alpha\in \{AB,ABB\}^+$, $\beta\in\{BA,BBA\}^+$ and $t\in T^*$, then for $w=\alpha\beta t$, $w\Ra w'\leadsto_{m.1}w''\leadsto_{m.2}w'''$ is only possible if $\alpha=\alpha'\alpha''$ and $\beta=\beta''\beta'$ such that $\alpha'\in \{AB,ABB\}^*$, $\beta'\in\{BA,BBA\}^*$ and $\alpha''\beta''=ABBBA$.
Moreover, then we had applied matrix~$m1$ and $w'=w''=\alpha'A\#\#\# A\beta't$ and $w'''=\alpha'A\gamma A\beta't$, with $m=m2$ and $\gamma\in\{\startaux\#\#,\#\startaux\#,\#\#\startaux\}$.

\smallskip
\noindent
\underline{Claim 2:}  If $\alpha\in \{AB,ABB\}^+$ and $t\in T^*$, then for $w=\alpha t$, $w\Ra w'\leadsto_{m.1}w''\leadsto_{m.2}w'''$ is only possible if $\alpha = \alpha_1ABB\alpha_2AB$, with $\alpha_1,\alpha_2\in\{AB,ABB\}^*$.
Moreover, then we had applied matrix~$m1$ first and then $m=m2$,  $w'=w''= \alpha_1A\#\#\alpha_2A\#  t$ and $w'''=\alpha_1A\gamma_1\alpha_2A\gamma_2  t$, with $\gamma_1\gamma_2\in\{\startaux\#\#,\#\startaux\#,\#\#\startaux\}$ and $|\gamma_1|=2$, $|\gamma_2|=1$.

\smallskip
\noindent
\underline{Claim 3:}  If $\beta\in\{BA,BBA\}^+$  and $t\in T^*$, then for $w=\beta t$, $w\Ra w'\leadsto_{m.1}w''\leadsto_{m.2}w'''$ is only possible if $\beta=BA\beta_1BBA\beta_2$, with  $\beta_1,\beta_2\in\{BA,BBA\}^*$.
Moreover, then we had applied matrix~$m1$ first and then $m=m2$,  $w'=w''=\#A\beta_1\#\#A \beta_2t$ and $w'''=\gamma_1A\beta_1\gamma_2 A \beta_2 t$, with $\gamma_1\gamma_2\in\{\startaux\#\#,\#\startaux\#,\#\#\startaux\}$ and $|\gamma_1|=1$, $|\gamma_2|=2$.

\smallskip
The basic observation is that any $S$ that appears in $\gamma_1\gamma_2$ in the formulation of Claims~2 and~3 must see an $A$ next to it. Therefore, the checks in $m2.3$ and $m2.4$ will catch it, so that we can conclude Claim~4 as stated in the previous proof. Hence, also Claim~5 remains valid as stated, and this allows us to write down a formal induction proof as before.
\end{proof}

It might be tempting to completely omit the test in $m1.4$ in order to reduce the degree even to two. However, although this seems to work for the standard cases, it fails when considering bad sentential forms like $\alpha t$ or $\beta t$ (with the usual understanding), as then, e.g., with $ABABB$, leading to $A\#A\#\#$, the $S$ could ``hide'' in the last occurrence of~$\#$ when applying $m2$.

In the conference version, we had a stronger claim in \cite[Theorem~11]{FerKRV2025}, based on the following matrices that should simulate the erasing rule $ABBBA\to\emptyword$:
\begin{eqnarray*}
m1 &=& [(B\to \#,\#),(B\to \#,\startsymbol),(B\to \#,\startaux),(\#\to \#,A\#A)]\\
m2 &=& [(\#\to \#,\#B), (A\to \#,B\#),(A\to \#,\#A),(\#\to \emptyword,A\#)]\\
m3 &=& [(\#\to \emptyword),(\#\to \emptyword),(\#\to \emptyword),(\#\to \emptyword)]
\end{eqnarray*}
This has led us to the claim $\mathrm{RE}=\mathrm{MF}(3;5,8,2,4)$. Unfortunately, we do not know if this claim is correct. Namely, in the original proof, we have overlooked the possibility to derive the empty word from $ABBAB$ by using these matrices. This oversight is the main reason why we had to worsen our construction as given now in the theorem above. These ideas had led us to conclude $\mathrm{RE}=\mathrm{MF}(3;6,10,4,3)$ by a different distribution of rules over matrices. Again, this would lead to the same problems as we experienced with the previous theorem. 
We spare details as this is now further improved by Remark~\ref{rem-26933}. 

\begin{toappendix}
\subsection{{\color{black}Discussing $(3+1,1)$-GNF versus $(3,1)$-GNF}}
\label{sec:why-newNF}
{\color{black}Let us now digress a bit into understanding better why we are usually considering $(3+1,1)$-GNF instead of the more traditional $(3,1)$-GNF.
Clearly, for the sake of saving nonterminals, the latter normal form offers some advantages. But this saving comes with a price. We can no longer guarantee that all terminals are situated at the right end of a derivable sentential form. To filter out bad sentential forms, further additional checks are required. This  will disable us to limit both the number of conditional rules and the length of the matrices. On the positive side, this proves that (only) 3 nonterminals are sufficient to generate each recursively enumerable language with some matrix forbidding grammar. More precisely, we can prove:}

\begin{theorem} \label{thm-33*1*}
$\mathrm{RE} = \mathrm{MF}(3;3,*,1,*)$.
\end{theorem}

\begin{proof}
Let us start with a type-0 grammar $G=(N,T,P,\startsymbol)$ in $(3,1)$-GNF where $T=\{a_1,\ldots,a_n\}$.
The rule $ABBBA\to\emptyword$ is supposed to be simulated by the following single but long matrix\textcolor{black}{, which is the only conditional matrix in the MF grammar~$G'$ that we construct to simulate~$G$}:    
\begin{align*}
m= [(B \to \startsymbol , \startsymbol ), (B \to \startsymbol ), (B \to \startsymbol ), \\
(\startsymbol  \to \startsymbol , B\startsymbol ), (\startsymbol  \to \startsymbol , \startsymbol B), (\startsymbol  \to \startsymbol , \startsymbol A\startsymbol ),\\
(\startsymbol  \to \startsymbol , a_1\startsymbol ), \ldots, (\startsymbol  \to \startsymbol , a_n\startsymbol ), \\
(A \to \startsymbol ), (A \to \startsymbol ), (\startsymbol  \to \startsymbol , A\startsymbol ), (\startsymbol  \to \startsymbol , \startsymbol A), \\
(\startsymbol  \to \emptyword)^5 
]
\end{align*}

Given a sentential form which can be generated by the context-free rules of~$G$, $w=\alpha A BBBA\beta $ where $\alpha\in\{AB, ABB\}^*$ and $\beta\in(\{BA,BBA\}\cup T)^*$, the intended use of $m$ is the following:
\color{black}
\begin{align*}
    \alpha ABBBA\beta &\leadsto_1 \alpha A\startsymbol BBA\beta \leadsto_2 \alpha A\startsymbol\startsymbol BA\beta \leadsto_3  \alpha A\startsymbol\startsymbol\startsymbol A\beta \\ 
    &\leadsto_4\ldots\leadsto_6\alpha A\startsymbol\startsymbol\startsymbol A\beta \leadsto_{6+1}\ldots\leadsto_{6+n}\alpha A \startsymbol\startsymbol\startsymbol A \beta  
\\
&    \leadsto_{7+n}\alpha \startsymbol\startsymbol\startsymbol\startsymbol A\beta \leadsto_{8+n} 
     \alpha \startsymbol\startsymbol\startsymbol\startsymbol \startsymbol\beta \leadsto_{9+n}\ldots
     \\
     & \leadsto_{10+n}\alpha \startsymbol\startsymbol\startsymbol\startsymbol \startsymbol\beta
   \leadsto_{11+n}\ldots \leadsto_{15+n}\alpha \beta
\end{align*}

\color{black}
For all context-free rules $\startsymbol \to x$ of~$G$, we introduce single-rule unconditional matrices $[( \startsymbol \to x)]$ into~$G'$ as usual.

If $\startsymbol\Rightarrow_G^*w\Rightarrow_Gw'$, then this last derivation step was either by a context-free rule, which can be simulated by the corresponding unconditional matrix, or by applying $ABBBA\to \emptyword$, which can be simulated by~$m$ as described, so that $w\Rightarrow_{G'}w'$ follows. 
By induction on the number of derivation steps of~$G$, this implies that $L(G)\subseteq L(G')$.

\color{black}
For the converse implication, we first make some preliminary observations. For a simplified wording, let us call a substring $B^k$ of~$w$ a \emph{$B$-block} if $w=w_1B^kw_2$ and neither $w_1$ ends with a $B$ nor $w_2$ starts with a~$B$. Two $B$-blocks $B^k$ and $B^\ell$ of~$w$ are \emph{neighbored} if $w=w_1B^kw_2B^\ell w_3$ and $w_2$ contains no~$B$. We say that $m$ \emph{touches} a $B$-block $B^k$ of~$w$ (within $w\Rightarrow_m w'$) if at least one $B$-occurrence with this $B$-block is replaced by $\startsymbol$ (by one of the first three rules of~$m$) and hence finally deleted (by one of the last five rules).
\\[1ex]
\noindent\underline{Observation~1:} Consider $w\Rightarrow_{m}w'$. 
If some $B$-block is touched, 
then all $B$-occurrences in this $B$-block have to be replaced by~$\startsymbol$, using the first three rules of~$m$.
\\
\noindent\emph{Proof.} Consider a $B$-block $B^k$ in~$w$, i.e., $w=w_1B^kw_2$. If one occurrence of~$B$ within $B^k$ is replaced, then either $k=1$ and the claim trivially holds, or a substring from $\{\startsymbol B,B\startsymbol\}$ is created, which would block the derivation due to the forbidden contexts of Rules~4 and~5. The only possibility to pass these tests is hence to turn all $B$-occurrences in this $B$-block $B^k$ into $\startsymbol$.\hfill$\Diamond$ \\[1ex]
\noindent\underline{Observation~2:} Consider $w\Rightarrow_{m}w'$ and assume that $\startsymbol\Rightarrow_G^*w$. Two neighbored $B$-blocks cannot have been touched.
\\
\noindent\emph{Proof.} Consider two neighbored $B$-blocks in~$w$, i.e., $w=w_1B^kw_2B^\ell w_3$. Assume for the sake of contradiction that both have been touched.
By Observation~1, we know that all $B$-occurrences of $B^k$ and $B^\ell$ must be replaced by~$\startsymbol$ when applying the first three rules of~$m$. As $w\Rightarrow_mw'$, $w$ cannot contain~$\startsymbol$. 
As $\startsymbol\Rightarrow_G^*w$, $w\in \{AB,ABB\}^*(T\cup \{BA,BBA\})^*$, so that either $w_2$ ends with a terminal, or $w_2=A$. If $w_2$ ends with a terminal, then we cannot have $w\Rightarrow_{m}w'$, because the Rules~7 through $6+n$ block as the $B$-block $B^\ell$ was turned into the substring $\startsymbol^\ell$.  If $w_2=A$, then we have the substring $\startsymbol A\startsymbol$ after applying the first three rules of~$m$, because we assumed two neighbored $B$-blocks in~$w$ that are touched. \hfill$\Diamond$\\\noindent\underline{Observation~3:} Consider $w\Rightarrow_{m}w'$ and assume that $\startsymbol\Rightarrow_G^*w$. Two different $B$-blocks cannot have been touched.
\\
\noindent\emph{Proof.} Consider two different $B$-blocks in~$w$, i.e., $w=w_1B^kw_2B^\ell w_3$. Assume for the sake of contradiction that both have been touched. By Observation~2, they cannot be neighbored blocks. Yet, as in the argument of  Observation~2, all $B$-occurrences of $B^k$ and $B^\ell$ must be replaced by~$\startsymbol$ when applying the first three rules of~$m$. Furthermore, we can conclude that $w_2$ ends with $A$ to survive the tests of Rules~7 through $6+n$.  As $w\in \{AB,ABB\}^*(T\cup \{BA,BBA\})^*$ and $w_2$ contains a $B$-occurrence but $w_1$ does not end with a terminal due to Rules~7 through $6+n$, either $w$ starts with an~$A$ or not.\\ Case~1: If  $w$ starts with an~$A$, then $w_1$ must also end with an~$A$.\\ Case 1a: If $w_2$ starts with an $A$, then we know that after executing the first three rules of~$m$, we obtain a string with three different occurrences of~$A$ that are next to some~$\startsymbol$, namely, at the end of~$w_1$ and both at the beginning and end of $w_2$. However, in order to survive the forbidden context tests $A\startsymbol$ and $\startsymbol A$ of Rules $9+n$ and $10+n$, we have to turn all $A$'s that are next to~$\startsymbol$ into~$\startsymbol$. By the pigeonhole principle, one of the three different locations of $A$'s next to~$\startsymbol$ will remain, contradicting our assumption that $w\Rightarrow_m w'$.\\ 
Case 1b: If $w_2$ does not start with an~$A$, it must start with a terminal symbol. Hence, there must be an~$A$ to the right of $B^\ell$ in~$w$. Again, we have three different $A$'s next to $\startsymbol$ after applying the first three rules of~$m$, so that $w\Rightarrow_m w'$ is impossible by he forbidden context tests $A\startsymbol$ and $\startsymbol A$ of Rules $9+n$ and $10+n$.\\ Case~2: If $w$ (and hence $w_1$) does not start with an~$A$, it must start with a terminal symbol or with a~$B$. In either case, $w\in (T\cup \{BA,BBA\})^*$, so that $w_2$ must start with an~$A$ (and end with a different~$A$) and also $w_3$ must start with an~$A$. Again, we have three different $A$'s next to~$\startsymbol$ after applying the first three rules of~$m$, contradicting our assumption that $w\Rightarrow_m w'$.
\hfill$\Diamond$
\\[1ex]
Based on these observations, we are now proving the following\\ \underline{Claim}: Let $w$ be derivable both in $G$ and in $G'$ and assume $w\Rightarrow_m w'$. Then, $w\Rightarrow_Gw'$ by applying the rule $ABBBA\to\emptyword$.
\\\emph{Proof.} As $w\Rightarrow_m w'$, $w$ does not contain $\startsymbol$. As $w$ is derivable in~$G$, $w\in \{AB,ABB\}^*(T\cup \{BA,BBA\})^*$. If the largest $B$-block of~$w$ has length at most~2, then $w\Rightarrow_m w'$ is impossible by Observation~3.
Hence, $w$ contains the subword $BBB$ and hence a center of the form $ABBBBA$ or $ABBBA$ as there is no other position in~$w$ that can host the subword $BBB$. Again  by Observation~3, it is not possible to touch any $B$-block that is not in the center, because this would mean to touch two different $B$-blocks. By Observation~1, all $B$'s in the center must be turned into~$\startsymbol$, which is only possible if the center was $ABBBA$ as we only have three rules of the form $B\to\startsymbol$ in~$m$. Hence, $w=\alpha ABBBA\beta$ with $\alpha\in\{AB, ABB\}^*$ and $\beta\in(\{BA,BBA\}\cup T)^*$. Moreover, we conclude that after applying the first three rules of~$m$, we must arrive at $\alpha A\startsymbol\startsymbol\startsymbol A\beta$ by Observation~1. The two occurrences of $A$ adjacent to the block $S'S'S'$ must vanish by the Rules $7+n$ and $8+n$ in order to pass the tests of Rules $9+n$ and $10+n$. Therefore, after applying Rules $7+n$ and $8+n$, we must arrive at the string $\alpha \startsymbol\startsymbol\startsymbol\startsymbol \startsymbol\beta$, so that executing the last five rules leads to $\alpha\beta$ as claimed.\hfill$\Diamond$

By a rather straightforward induction argument on the number of matrix applications of~$G'$, the converse inclusion $L(G')\subseteq L(G)$ follows.
\end{proof}

\color{black}
The astute reader might have wondered if we really need the forbidden context length~3 ($\startsymbol A\startsymbol$; see Rule 6), as we used this possibility only in one place in the preceding construction. Also, as we use the forbidden contexts $\startsymbol A$ and $A\startsymbol$ later in the rules, why not these two contexts together forbids the substring $\startsymbol A\startsymbol$? To understand this, let us consider a matrix $m'$ that is obtained from~$m$ by removing Rule~6. Moreover, recall that $ABABBt$ is a legitimate string (but with a invalid center) that is derivable in $G$ and hence also in $G'$. Now, by applying the first three rules of $m'$, we could arrive at $A\startsymbol A\startsymbol\startsymbol t$. As there are exactly two $A$-occurrences that are next to $\startsymbol$-occurrences, we can further turn them into $\startsymbol$ and hence indeed, $ABABBt\Rightarrow_{m'}t$ is possible. Hence, the forbidden context check of $\startsymbol A\startsymbol$ is crucial before any $A$ has to be changed. However, if we consider, as an additional descriptional complexity measure designed in the spirit of \emph{distance to simplicity} as discussed in \cite{FerKupRam2026c}, then we could quantify that there is only one rule that actually uses a degree of three.

Also, observe that one can get an immediate corollary with a bounded matrix from the previous construction when using $(3+1,1)$-GNF instead of $(3,1)$-GNF, as the rules of the form $(\startsymbol\to \startsymbol,a_i\startsymbol)$ can be omitted. However, the resulting constants are worse than the ones from Theorem~\ref{thm-2410110} and therefore we are not considering that result.

\end{toappendix}

\color{black}

\section{Conclusions}
\label{sec:conclusions}

In this paper, we started to explore the Pareto frontier of computability for matrix forbidding grammars, a new formalism that we introduced here as well. We showed that matrix forbidding grammars of various sizes are computationally complete.
The most interesting question is of course if this Pareto frontier is delineated correctly. More specifically, tools should be developed that allow to prove that certain language families are not characterizing RE. \LV{As a future work, one can consider other normal forms, mainly derived by Geffert to obtain computational completeness for matrix forbidding grammars with other trade-off or better descriptional complexity parameters.}

\section*{Acknowledgement}
The first and the second authors thank DST-DAAD project  (referring to \\ DST/IND/DAAD\-P-01-2024(G) respectively DAAD PPP 57724085) and the work was carried out under the scope of the project. The work was initiated when the second author visited the Institute of the fourth author during June 2024 and the visit was supported by the University of Debrecen Scientific Research Bridging Fund (DETKA).
\bibliographystyle{plain}
\bibliography{ab,henArXiV}

\end{document}